\documentclass[preprint,12pt,sort&compress]{elsarticle}
\usepackage[T1]{fontenc}
\usepackage[utf8]{inputenc}
\usepackage[russian,english]{babel}
\usepackage{amsmath,amssymb,booktabs,graphicx,siunitx,placeins,hyperref}

\hypersetup{colorlinks=true,linkcolor=black,citecolor=black,urlcolor=blue}
\journal{Nuclear Physics A}
\begin{document}
\begin{frontmatter}
\title{Quantum-to-thermal crossover of fission-fragment spin correlations in the cold axial scission model}
\author[vsu]{D. E. Lyubashevsky}\corref{cor1}
\ead{dima_physicist@mail.ru}
\author[vsu]{J. D. Shcherbina}
\author[vsu,jinr]{A. C. Perez Moreno}
\author[vsu]{S. V. Klyuchnikov}
\author[vsu]{M. I. Ryabtseva}
\cortext[cor1]{Corresponding author.}
\address[vsu]{Department of Nuclear Physics, Voronezh State University, Voronezh 394006, Russian Federation}
\address[jinr]{Frank Laboratory of Neutron Physics, Joint Institute for Nuclear Research, Dubna 141980, Russian Federation}
\begin{abstract}
We derive a criterion for the reversal of transverse spin correlations in an axially symmetric two-fragment configuration. Within the harmonic Hamiltonian with a coupled inertia and curvature matrix, the canonical momentum covariance interpolates exactly between the zero-point limit and classical equipartition. If the two normal modes give opposite off-diagonal contributions, the sign is governed by a ratio of their momentum widths; a unique crossover follows from an explicit inequality. The criterion extends to number-diagonal nonthermal occupations without assuming a Gaussian density for those states. Reanalysis of 839 baseline and 452 alternative-geometry archived configurations for $^{233}$Th, $^{236}$U, $^{239}$U, $^{240}$Pu and $^{252}$Cf finds this inequality satisfied in all 1291 cases. Yield-weighted component correlations vanish at 0.81--0.91 MeV in the baseline geometry and 1.05--1.13 MeV in the inner energy-balance geometry. Mean minimum selective-excitation energies per channel are 0.47--0.54 MeV in the baseline sample. Spin magnitudes increase with canonical occupation, whereas their correlations remain weak near the crossover. Comparison with microscopic orbital and spin marginals and a conditional analysis of post-neutron spins constrain the interpretation; the $^{144}$Ba TKE data are discussed through an explicitly limited evaporation proxy, not fitted. The crossover is a diagnostic of angular-mode occupation, not a measured nuclear temperature or evidence of a thermodynamic phase transition.
\end{abstract}
\end{frontmatter}\section{Introduction}
The spins of primary fission fragments are substantial even for a weakly rotating parent. The conservation of angular momentum alone does not determine the magnitudes, their mutual orientation, or their relation to the separation axis. In particular, a large inertia of relative motion allows an orbital momentum to compensate the sum of intrinsic spins at modest rotational energy. The collective rotations identified in liquid-drop studies \cite{nix,nixrep,bohr} provide a useful separation of transverse and longitudinal motion. In the cold axial hypothesis developed in Refs.~\cite{kad,own,cpc}, the transverse angular motion is quantized near rupture; the shape relaxation of initially deformed fragments can supply later evaporation energy. Coldness of an angular subsystem does not establish zero intrinsic excitation of the entire fissioning nucleus.

The experiment of Wilson et al.~\cite{wil} concerns spins after neutron emission, inferred from gamma cascades. It does not measure a joint distribution of primary spin vectors. Randrup and Vogt \cite{rv,r22} explained why statistical excitation of correlated collective rotations can yield weak fragment-spin correlations. Microscopic time-dependent calculations and projections \cite{bul,sc,li} address a different observable, including the relative orbital momentum and quantum spin projections. De-excitation modifies the spin information \cite{st,wil72,gj}; comparison must distinguish primary, post-neutron and entry-to-yrast spins. Both weak correlations of the magnitudes and sizeable orientation correlations are possible in the same distribution.

The evidence for a weak dependence of the $^{144}$Ba entry spin on fragment total kinetic energy (TKE) \cite{giha} is particularly relevant, but it does not by itself discriminate zero-point motion from shape-dependent excitation or evaporation. Quantum dinuclear models already treat angular dynamics and deformation-dependent spin generation \cite{sh,rah,rah26}. The 2026 transport analysis of Randrup et al.~\cite{r26} finds that rotational modes may decouple from equilibrium before rupture, when exchange becomes inefficient. It would therefore be inconsistent to equate a canonical angular occupation parameter with the temperature of the entire nucleus. The present contribution is not the introduction of quantum oscillations or of a finite-temperature oscillator. It is an exact sign criterion for a coupled two-mode transverse subsystem, its nonthermal energy bound, and a systematic numerical assessment across five fissioning systems with specified model inputs.

\section{Collective Hamiltonian and thermal covariance}
\subsection{Kinematics and the cold limit}
ChatGPT (OpenAI) assisted with the development and checking of the analysis scripts and mathematical expressions, and with plotting code. Numerical results are obtained from the specified model inputs and numerical routines (including the identified Monte Carlo checks), not from language-model-generated numerical data. The accompanying source code and input tables specify the computational procedure; no new microscopic event data were generated by the language model.

Let $\theta_i$ be a small rotation of fragment $i$ relative to the line of centers in one transverse plane. The two planes are equivalent in the axial harmonic approximation. Introduce the inertia of relative rotation $I_0=\mu D^2$, where $D$ is the center separation and $\mu$ is the reduced mass, and intrinsic transverse inertias $I_1,I_2$. Eliminating the overall rotation at zero total transverse angular momentum gives

\begin{equation}H=\tfrac12\mathbf p^T M^{-1}\mathbf p+\tfrac12\boldsymbol\theta^T K\boldsymbol\theta,\qquad K_{ij}=\left.\frac{\partial^2 V}{\partial\theta_i\partial\theta_j}\right|_0.\label{ham}\end{equation}
\begin{equation}M=\operatorname{diag}(I_1,I_2)-\frac{\mathbf i\mathbf i^T}{I_0+I_1+I_2},\qquad \mathbf i=(I_1,I_2)^T.\label{mass}\end{equation}
Indeed, the classical kinetic energy before reduction is $\frac12 I_0\dot\psi^2+\sum_i\frac12 I_i(\dot\psi+\dot\theta_i)^2$. The cyclic coordinate $\psi$ has conjugate momentum $J_{\rm tot}$. At $J_{\rm tot}=0$, eliminating $\dot\psi$ gives Eq.~\eqref{mass}; $p_i$ is then the intrinsic angular momentum component. Both inertias and the curvature matrix must be positive definite for the oscillator construction. We assume a small incident spin for the neutron-induced systems; for spontaneous fission of the even-even $^{252}$Cf ground state the total initial spin is zero. We neglect pre-fission emission. Strict axial symmetry makes a relative twist about the symmetry axes cyclic. Its collective ground rotor sector has zero longitudinal momentum. This does not exclude intrinsic angular momentum in odd fragments or nonaxial motion \cite{nixrep,sc,li}. Finite angular occupation considered here remains restricted to transverse modes.

\begin{equation}Kv_a=\omega_a^2 Mv_a,\qquad v_a^TMv_b=\delta_{ab},\qquad u_a=Mv_a,\quad e_a=\hbar\omega_a.\label{eig}\end{equation}
We use numerical units in which angular momenta are expressed in $\hbar$, inertias in $\hbar^2$/MeV, and $e_a$ in MeV. The following covariance formulas are in these units ($\hbar=1$); a physical covariance is obtained by multiplication by $\hbar^2$. The transformation $\theta=Vq$, $p=MV\pi$ is canonical since $V^TMV=1$. The resulting Hamiltonian is a sum of independent normal oscillators. A second transverse plane is a statistically identical copy. At fixed geometry the zero-point momentum covariance is

\begin{equation}S_0=\tfrac12\sum_a e_a u_au_a^T,\qquad 4S_0M^{-1}S_0=K.\label{s0}\end{equation}
\begin{equation}S_0=\frac{K+dM}{2\sqrt{\operatorname{tr}(M^{-1}K)+2d}},\qquad d=\sqrt{\det K/\det M}.\label{closed}\end{equation}
Equation~\eqref{closed} follows from the positive square root of the symmetric matrix $M^{-1/2}KM^{-1/2}$ and is an independent numerical check, not an additional approximation. The full covariance retains mode mixing. The pure wriggling and bending coordinates are in general not normal coordinates. If $a_i=I_i/(I_1+I_2)$, define $W=J_1+J_2$ and $B=a_2J_1-a_1J_2$ separately for each transverse component; in two dimensions their widths are $C_w=2\langle W_x^2\rangle$, $C_b=2\langle B_x^2\rangle$, and $C_{wb}=2\langle W_xB_x\rangle$. These have dimension of squared angular momentum, unlike $K$.

\begin{equation}2S_{12}=a_1a_2C_w-C_b+(a_2-a_1)C_{wb}.\label{decomp}\end{equation}
\subsection{Canonical excitation}
Write $\tau=k_BT$ for the angular occupation scale. It is an energy, not an independent measurement of the intrinsic temperature. The Gibbs state of the positive quadratic Hamiltonian gives the exact covariance

\begin{equation}S(\tau)=\tfrac12\sum_{a=\ell,h}f_a(\tau)u_au_a^T,\qquad f_a(\tau)=e_a\coth\!\left(\frac{e_a}{2\tau}\right).\label{thermal}\end{equation}
\begin{equation}\Delta E(\tau)=2\sum_a\frac{e_a}{\exp(e_a/\tau)-1},\qquad E_{\rm zp}=e_\ell+e_h.\label{energy}\end{equation}
The factor two in the excitation energy counts the two transverse copies. The zero-point term is not counted again in $\Delta E$. This distinction matters for any energy-balance interpretation. At $\tau=0$ we use $f_a=e_a$, rather than evaluating a singular expression numerically. At large $\tau$, expansion of the hyperbolic cotangent gives

\begin{equation}S(\tau)=\tau M+\frac{K}{12\tau}+O(\tau^{-3}).\label{asym}\end{equation}
\begin{equation}\rho(\tau)=\frac{S_{12}}{\sqrt{S_{11}S_{22}}},\qquad \rho_\infty=-\sqrt{\frac{I_1I_2}{(I_0+I_1)(I_0+I_2)}}.\label{rho}\end{equation}
The asymptote is the classical transverse equilibrium covariance, not a claim that the actual transport calculation reaches equilibrium. In the limit $I_0\to\infty$ the classical correlation vanishes, but the cold covariance can retain a potential-induced off-diagonal element. Thus a large reservoir weakens the kinematic constraint without eliminating potential coupling. The finite-$\tau$ calculation establishes a controlled interpolation at fixed $M,K$; it does not assume that those matrices remain constant along a physical fission trajectory.

\section{Exact reversal criterion and nonthermal bound}
Order the modes by $0<e_\ell<e_h$. Define $c_a=u_{1a}u_{2a}$ and $q=e_h/e_\ell$. Then $2S_{12}=c_\ell f_\ell+c_hf_h$. In the configurations considered here $c_\ell<0<c_h$, and both endpoints have opposite signs. The threshold is

\begin{equation}r_*=-c_\ell/c_h,\qquad R(\tau)=\frac{f_h}{f_\ell}=q\frac{\tanh(e_\ell/2\tau)}{\tanh(e_h/2\tau)}.\label{ratio}\end{equation}
\begin{equation}\boxed{1<r_*<q\quad\Longrightarrow\quad\exists!\,\tau_* >0:\rho(\tau_*)=0.}\label{criterion}\end{equation}
For proof set $x=e_\ell/(2\tau)$. The logarithmic derivative of $\tanh x/\tanh(qx)$ is $2/\sinh(2x)-2q/\sinh(2qx)>0$ for $q>1$, since $\sinh y/y$ is increasing for $y>0$. Hence $R$ decreases continuously from $q$ to one as $\tau$ increases. Equation~\eqref{criterion} is necessary and sufficient for an interior root under the stated sign pattern; the endpoint cases give only a boundary zero. Degenerate eigenenergies, vanishing coefficients and equal-sign contributions require separate treatment, and are not assumed to produce a crossover. The sign of $\rho$ is that of $R-r_*$. Moreover, $\rho=(aR-b)/\sqrt{(pR+d_1)(gR+h)}$ with $a,b>0$ and positive squared eigenvector coefficients $p,d_1,g,h$. Differentiation gives a positive numerator proportional to $[a(ph+d_1g)+2bpg]R+2ad_1h+b(ph+d_1g)$. Thus $\rho$ strictly decreases along the canonical path for the present channels. A fixed positive-weight average also has a unique root if its endpoints straddle zero. This argument does not require the eigenvectors to correspond to pure wriggling or bending.

\subsection{Occupation-space criterion}
For a density operator diagonal in independent oscillator occupation numbers, without anomalous or intermode coherences and with equal mean occupations in both transverse copies, the second moments follow by replacing $f_a$ with $e_a(2\bar n_a+1)$. The occupation numbers need not be thermal. The reversal boundary is

\begin{equation}\frac{2\bar n_\ell+1}{2\bar n_h+1}=\frac{q}{r_*},\qquad \Delta E=2(e_\ell\bar n_\ell+e_h\bar n_h).\label{occ}\end{equation}
\begin{equation}\boxed{\Delta E_{\min}=e_\ell(q/r_*-1),\quad \bar n_h=0.}\label{min}\end{equation}
The minimum is the excitation required to reach zero covariance, with strictly negative covariance possible for a slightly larger low-mode population. To verify it substitute the boundary into the energy: the energy increases linearly with $\bar n_h\geq0$. The stated bound is on the ensemble mean energy in this class of states, not a lower bound for all coherent or squeezed states and not the energy of an individual event. An arbitrary number-diagonal state is generally non-Gaussian; its angle and magnitude probabilities cannot be inferred from its covariance alone. We therefore calculate only second moments for the nonthermal occupation grid. This distinction prevents a temperature interpretation of a nonthermal state merely because it has the same covariance sign.

\subsection{Scaling and identifiability}
\begin{equation}M\to\lambda M,\ K\to\kappa K:\quad e_a\to\sqrt{\kappa/\lambda}\,e_a,\quad \tau_*\to\sqrt{\kappa/\lambda}\,\tau_*.\label{scale}\end{equation}
Under this common scaling $u_a\to\sqrt{\lambda}u_a$, so $r_*$ and $q$ do not change. At the scaled temperature, $S\to\sqrt{\lambda\kappa}S$; mean spin magnitudes scale as $(\lambda\kappa)^{1/4}$. The crossover energy and the absolute spin scale therefore constrain different combinations of inertia and stiffness. The exact scaling also implies that a crossover alone is not a thermometer without independently constrained matrices. Selective rescaling of intrinsic inertias with fixed orbital inertia is not covered by this identity; it is examined numerically below.

\section{Scission configurations and numerical inputs}
The input matrices originate from the previous cold-scission calculations, not a new potential fit. We use $^{232}$Th(n,f), $^{235}$U(n,f), $^{238}$U(n,f), $^{239}$Pu(n,f) and $^{252}$Cf(sf), denoted by nominal compound masses 233, 236, 239, 240 and 252. The Wilson induced-fission data refer to mean neutron energy 1.9 MeV; the AMPLIFI calculations are low-energy microscopic references rather than measurements at the same excitation. We do not change the underlying data by adjusting temperatures to their results. The archived geometries have two sources: for U-236 and Pu-240 the previous primary-pair atlas and neutron/deformation input, and for the three Wilson systems a surrogate set of primary channels feeding the measured residual isotopes.

\subsection{Deformation and curvature reconstruction}
The inherited procedure estimates deformation energy as $U_i=7\nu_i+3$ MeV and solves $F_i(\beta_{\rm sc})-F_i(\beta_{\rm eq})=U_i$ on the increasing prolate branch. Here $F_i=c_2\beta^2+c_3\beta^3$, with $x=Z^2/(45A)$, $c_2=16A^{2/3}0.4(1-x)(2/3)^2$ MeV and $c_3=-16A^{2/3}0.0381(1-2x)(2/3)^3$ MeV. The equilibrium deformations are taken from the archived evaluation including FRDM(2012) \cite{frdm}. This is a phenomenological input-energy prescription; using all this energy for deformation is not a measurement of the shape or of the partition of intrinsic excitation. For the numerical potential, diffuse spheroidal densities are normalized to the respective masses at reference central density $0.16$ fm$^{-3}$ and diffuseness 0.55 fm. The rigid-body transverse inertias are proportional to $m_i(b_i^2+c_i^2)/5$ for transverse and longitudinal semiaxes $b_i,c_i$. The nuclear contribution uses local isoscalar SkM* terms \cite{skm}; the Coulomb term uses charge folding. This is not a full Skyrme functional calculation. The archive retains nuclear and Coulomb contributions to the Hessian separately, grids 0.35 and 0.30 fm, and a finite angular difference step 0.02 rad with Richardson refinement.

For the Wilson sets a baseline gap of 1.5 fm was previously used. This does not enforce an energy balance. An alternative inner branch solves $V_N(D)+V_C(D)=Q-U_L-U_H$, with $Q$ evaluated from the archived masses \cite{ame}; it is a separate fixed-geometry scenario. It does not enforce a balance including the zero-point energy, finite angular excitation, radial kinetic energy, or other intrinsic degrees of freedom. Accordingly, the finite-$\tau$ calculation is conditional on the matrices, not an energy-conserving finite-excitation scission calculation. The U/Pu baseline geometries follow the archived pair-specific distances. We distinguish matrix re-evaluation from expensive potential integration, which was not repeated for this paper.

\subsection{Channel enumeration and weights}
Wilson et al. tabulate 29, 33 and 31 residual isotope spin estimates for Th, U and Cf, with evaluated individual yields \cite{wil,endf}. For a complementary residual charge pair with total missing mass $N= A_{\rm CN}-A_{\rm res,L}-A_{\rm res,H}$, the archived reconstruction enumerates $0\leq N\leq8$ and all $n_L+n_H=N$. The unnormalized surrogate probability is $Y_LY_H\binom{N}{n_L}2^{-N}$. These weights are not measured joint yields. They do not determine the true distribution of neutron sharing. No measured Wilson spin is used as a primary spin input in the direct matrix evaluation. The comparison of residual means below is instead conditional on this channel enumeration. For U/Pu the original atlas contains 191 and 206 complementary even-even pairs, of which 167 and 160 have the required matrix inputs. Of these only 62 and 71 have positive archived weights. Zero or missing weights are not interpreted as physical zero yields. The alternative geometry keeps 145, 189 and 118 positive solutions, carrying 96.78, 73.35 and 65.63 percent of the corresponding baseline surrogate weights. Results are normalized separately within the retained support. The total 1291 is the number of matrix solutions including repeated channels under different geometries, not the number of distinct physical fission channels.

\begin{table}[!htbp]\centering\small
\caption{Coverage of the archived inputs. B: baseline, I: inner branch.}
\begin{tabular}{lrrrr}\toprule
System & Geometry & $N$ & $N_{w>0}$ & $N_{*}$ \\ \midrule
$^{233}\mathrm{Th}$ & B & 154 & 154 & 154 \\
$^{236}\mathrm{U}$ & B & 167 & 62 & 167 \\
$^{239}\mathrm{U}$ & B & 208 & 208 & 208 \\
$^{240}\mathrm{Pu}$ & B & 160 & 71 & 160 \\
$^{252}\mathrm{Cf}$ & B & 150 & 150 & 150 \\
$^{233}\mathrm{Th}$ & I & 145 & 145 & 145 \\
$^{239}\mathrm{U}$ & I & 189 & 189 & 189 \\
$^{252}\mathrm{Cf}$ & I & 118 & 118 & 118 \\
\bottomrule\end{tabular}\end{table}

\section{Observables and averaging}
For a fixed channel the canonical momentum law is a centered Gaussian, with two identical independent transverse copies of $S$. We retain the classical planar interpretation of these quantum oscillator momentum components. It is not a projection onto discrete fragment spins and orbital angular momenta with exact Clebsch--Gordan weights. Let $Q_i=2S_{ii}$ and $\rho=S_{12}/\sqrt{S_{11}S_{22}}$. Integrating the two-dimensional density of each vector gives the Rayleigh marginal

\begin{equation}P_i(J)=\frac{2J}{Q_i}\exp(-J^2/Q_i),\quad \langle J_i\rangle=\frac{\sqrt{\pi Q_i}}{2},\quad \langle J_i^2\rangle=Q_i.\label{ray}\end{equation}
\begin{equation}P(L)=\frac{2L}{C_w}\exp(-L^2/C_w),\quad C_w=2(S_{11}+S_{22}+2S_{12}).\label{orb}\end{equation}
The orbital law uses $\mathbf L\simeq-(\mathbf J_1+\mathbf J_2)$ in the zero-total-spin sector. In the exact quantum case the magnitudes satisfy angular momentum triangle constraints and the orbital eigenvalue is $\sqrt{\Lambda(\Lambda+1)}\hbar$. We do not identify the arithmetic mean of a classical magnitude with an effective quantum mean defined by $\bar J(\bar J+1)=\sum_J P(J)J(J+1)$. For the microscopic comparison we use the arithmetic mean of the tabulated distribution where available. To compare the orbital distribution with integer markers we integrate the continuous law over unit bins, with the lower edge at zero for $\Lambda=0$. This prescription is a binning convention, not a spin projection.

\begin{equation}P(\Lambda)=\sum_i w_i\left[e^{-\max(0,\Lambda-1/2)^2/C_{w,i}}-e^{-(\Lambda+1/2)^2/C_{w,i}}\right].\label{bins}\end{equation}
The angular density of the two planar Gaussian vectors can be obtained by integrating the joint density over both radii and the common azimuth. Setting $u=\rho\cos\phi$ for $0\leq\phi\leq\pi$ gives

\begin{equation}P(\phi\mid\rho)=\frac{1-\rho^2}{\pi}\left[\frac1{1-u^2}+\frac{u(\pi/2+\arcsin u)}{(1-u^2)^{3/2}}\right].\label{angle}\end{equation}
\begin{equation}P(\phi>\pi/2\mid\rho)=\tfrac12(1-\rho).\label{obt}\end{equation}
One independent check of Eq.~\eqref{obt} follows by conditioning on the first vector. In standardized units the second vector is $\rho\mathbf X+\sqrt{1-\rho^2}\mathbf Z$ with independent standard planar normals. Conditional on $|\mathbf X|=r$, the obtuse probability is $\Phi(-\rho r/\sqrt{1-\rho^2})$. Integrating this against $r\exp(-r^2/2)$ gives Eq.~\eqref{obt}. Thus the sign reversal is a reversal of the preference between acute and obtuse angles in a canonical planar Gaussian channel. At zero component covariance the two vectors are independent within that channel, but a mixture can retain statistical dependence.

\begin{equation}c_{|J|}(\rho)=\frac{\pi}{4-\pi}\left[{}_2F_1(-1/2,-1/2;1;\rho^2)-1\right].\label{mag}\end{equation}
Equation~\eqref{mag} follows from the joint Rayleigh moment $\langle J_1J_2\rangle=\frac\pi4\sqrt{Q_1Q_2}{}_2F_1(-1/2,-1/2;1;\rho^2)$ and the two marginal variances $(1-\pi/4)Q_i$. Near zero, $c_{|J|}=\pi\rho^2/[4(4-\pi)]+O(\rho^4)$. Magnitude correlations therefore cannot determine the sign of the component correlation. This distinction is essential for interpreting the Wilson data and our previous correlation work \cite{wil,own}.

\subsection{Channel mixtures}
All means of channel observables use normalized weights $w_i$. Two component correlations need to be distinguished: the mean of the channel correlations and the correlation of the pooled Cartesian components. A zero of one is not in general a zero of the other.

\begin{equation}\overline\rho=\sum_i w_i\rho_i,\qquad \rho_{\rm pool}=\frac{\sum_iw_iS_{12,i}}{\sqrt{(\sum_iw_iS_{11,i})(\sum_iw_iS_{22,i})}}.\label{mix}\end{equation}
\begin{equation}\operatorname{Cov}_{\rm mix}(|J_1|,|J_2|)=\sum_iw_i\operatorname{Cov}_i+\operatorname{Cov}_w(\langle J_1\rangle_i,\langle J_2\rangle_i).\label{covmix}\end{equation}
The second term in Eq.~\eqref{covmix} can be negative even though the within-channel magnitude covariance is nonnegative. By Eq.~\eqref{obt}, $\overline\rho=0$ gives precisely equal probabilities of acute and obtuse angles for the mixture, not a constant angular density. The residual root-mean-square correlation $\sqrt{\sum_iw_i\rho_i^2}$ quantifies the remaining channel heterogeneity. Similarly the orbital mixture obeys $\langle L^4\rangle/\langle L^2\rangle^2=2\langle C_w^2\rangle_w/\langle C_w\rangle_w^2\geq2$. Thermal broadening at fixed geometry can change this normalized fourth moment and the absolute scale independently.

\section{Numerical results for five fissioning nuclei}
\subsection{Illustrative channel and sign criterion}
Consider $^{98}$Sr+$^{138}$Xe, a baseline U-236 channel (archive id 121). Its numerical matrices are

\begin{equation}M=\begin{pmatrix}32.398464&-4.054332\\-4.054332&49.228362\end{pmatrix},\quad K=\begin{pmatrix}109.758024&39.596668\\39.596668&89.946467\end{pmatrix}.\end{equation}
The eigenenergies are 1.115446 and 2.056301 MeV; $c_\ell=-19.013716$, $c_h=14.959385$. Consequently $r_*=1.271023$ and $q=1.84348$. The root is 0.845574 MeV, the excitation above the transverse ground state is 1.210325 MeV, and selective excitation requires $\bar n_\ell=0.225196$ at $\bar n_h=0$, or 0.502387 MeV. The mean spin magnitudes increase from 6.751/7.088 to 7.659/8.863 in the canonical crossover state. The orbital width increases from 141.098 to 174.703 in $\hbar^2$. The component correlation goes from +0.15679 in the ground state to $-0.10152$ in the classical limit. All these quantities follow from the same matrices, with no fit of the root.

\begin{figure}[!htbp]\centering\includegraphics[width=.94\linewidth,height=.53\textheight,keepaspectratio]{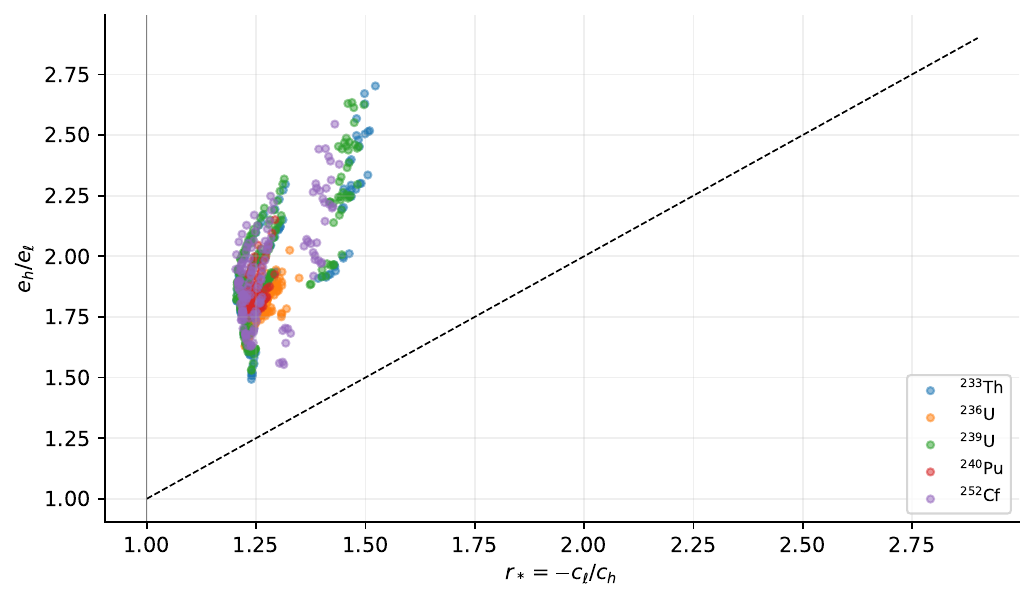}\caption{Position of the baseline matrix solutions relative to the exact criterion. All points satisfy $1<r_*<q$. The archive also contains 452 alternative-geometry solutions satisfying the same inequality. Plotting code was prepared with assistance from ChatGPT (OpenAI); curves and markers are based on the stated numerical inputs.}\end{figure}
Across all 1291 solutions, $q$ ranges from 1.493 to 2.760 and $r_*$ from 1.204 to 1.576. Both the cold and high-temperature endpoint signs and the intermediate criterion have been checked for each row, not inferred from averaged parameters. The result is a statement about the specified input ensemble, not about all possible fission channels. Unstable geometries are excluded before the oscillator problem is solved. In particular, the lack of a stable solution on an outer potential branch is a restriction on the construction and not a prediction of zero physical yield.

\subsection{Canonical crossover and excitation energy}
\begin{table}[!htbp]\centering\small
\caption{Mean eigenenergies and the canonical roots, in MeV. The pooled root uses the pooled correlation defined in the text, rather than the average of individual correlations.}
\begin{tabular}{lrrrrr}\toprule
System & G & $\langle e_\ell\rangle$ & $\langle e_h\rangle$ & $\tau_*$ & $\tau_{*,\rm pool}$ \\ \midrule
$^{233}\mathrm{Th}$ & B & 1.140 & 2.077 & 0.814 & 0.831 \\
$^{236}\mathrm{U}$ & B & 1.119 & 2.014 & 0.829 & 0.829 \\
$^{239}\mathrm{U}$ & B & 1.132 & 2.113 & 0.879 & 0.895 \\
$^{240}\mathrm{Pu}$ & B & 1.170 & 2.142 & 0.912 & 0.916 \\
$^{252}\mathrm{Cf}$ & B & 1.097 & 2.024 & 0.866 & 0.884 \\
$^{233}\mathrm{Th}$ & I & 1.480 & 2.731 & 1.046 & 1.089 \\
$^{239}\mathrm{U}$ & I & 1.414 & 2.699 & 1.127 & 1.173 \\
$^{252}\mathrm{Cf}$ & I & 1.254 & 2.401 & 1.050 & 1.092 \\
\bottomrule\end{tabular}\end{table}
\begin{figure}[!htbp]\centering\includegraphics[width=.94\linewidth,height=.53\textheight,keepaspectratio]{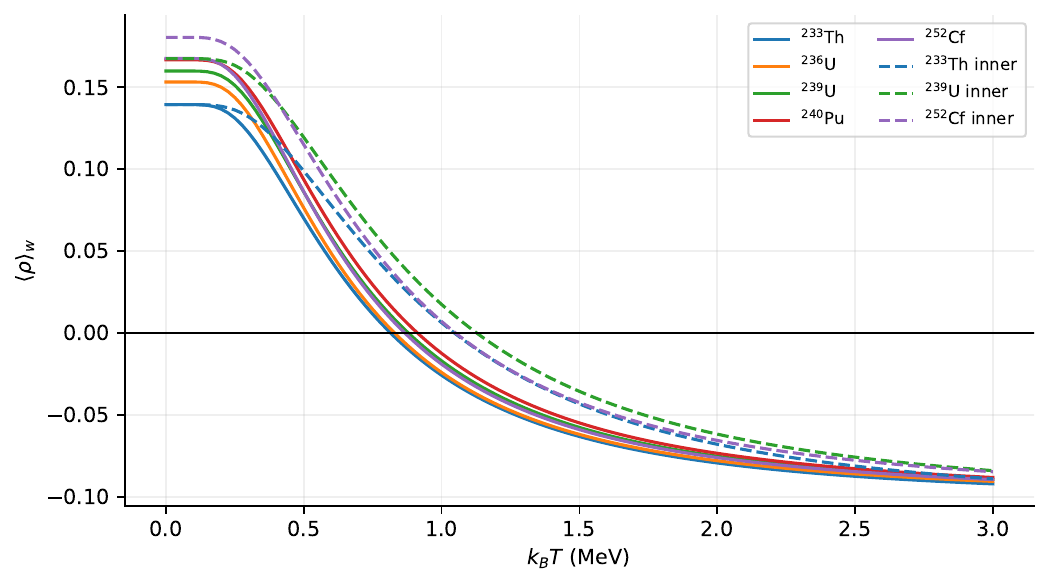}\caption{Mean component correlation as a function of $\tau$. Solid lines: baseline; dashed: alternative inner geometry. The horizontal axis is the angular occupation scale, not a measured intrinsic temperature. Plotting code was prepared with assistance from ChatGPT (OpenAI); curves and markers are based on the stated numerical inputs.}\end{figure}
\begin{figure}[!htbp]\centering\includegraphics[width=.94\linewidth,height=.53\textheight,keepaspectratio]{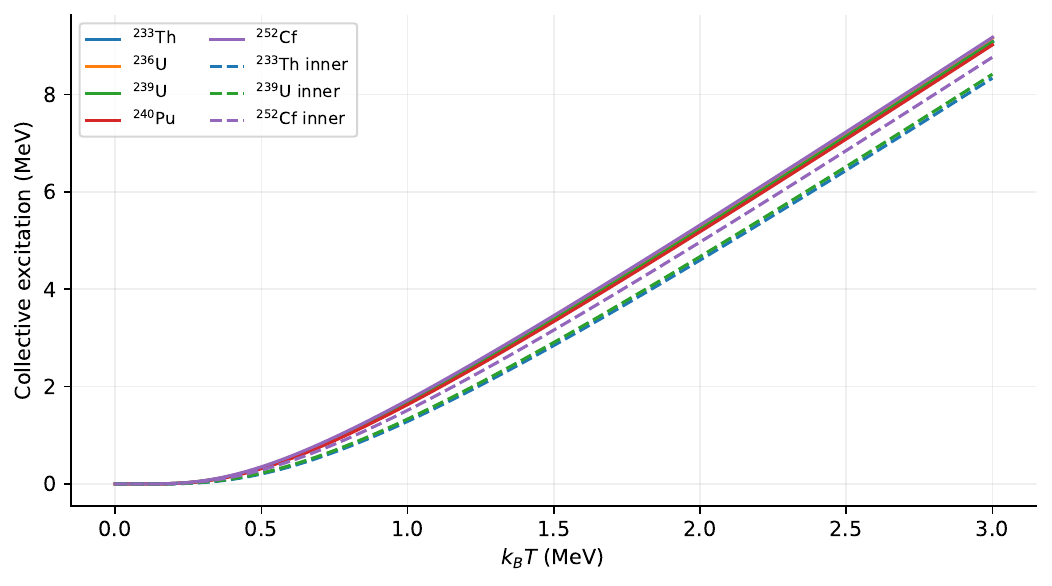}\caption{Mean excitation energy of the two doubly degenerate transverse modes above their ground state. The zero-point term is excluded. Plotting code was prepared with assistance from ChatGPT (OpenAI); curves and markers are based on the stated numerical inputs.}\end{figure}
\begin{table}[!htbp]\centering\small
\caption{Channel-root quantiles and excitation scales. All energy entries in MeV; quantiles are weighted descriptive ranges, not confidence intervals.}
\begin{tabular}{lrrrrrr}\toprule
System & G & $\tau_{5}$ & $\tau_{50}$ & $\tau_{95}$ & $\Delta E(\tau_*)$ & $\langle\Delta E_{\min}\rangle$ \\ \midrule
$^{233}\mathrm{Th}$ & B & 0.605 & 0.873 & 1.064 & 1.103 & 0.466 \\
$^{236}\mathrm{U}$ & B & 0.787 & 0.825 & 0.859 & 1.173 & 0.475 \\
$^{239}\mathrm{U}$ & B & 0.608 & 0.896 & 1.127 & 1.286 & 0.524 \\
$^{240}\mathrm{Pu}$ & B & 0.807 & 0.879 & 1.150 & 1.355 & 0.537 \\
$^{252}\mathrm{Cf}$ & B & 0.534 & 0.899 & 1.096 & 1.298 & 0.511 \\
$^{233}\mathrm{Th}$ & I & 0.591 & 1.047 & 1.581 & 1.414 & 0.609 \\
$^{239}\mathrm{U}$ & I & 0.639 & 1.072 & 1.696 & 1.702 & 0.694 \\
$^{252}\mathrm{Cf}$ & I & 0.535 & 1.016 & 1.512 & 1.665 & 0.650 \\
\bottomrule\end{tabular}\end{table}
The baseline roots lie in a narrow interval 0.814--0.912 MeV across the five systems, while the inner-branch roots lie between 1.046 and 1.127 MeV. These system-level roots are not arithmetic means of the individual roots. The latter have markedly different spreads; U-236 has a narrow positive-weight distribution, whereas the surrogate Wilson channels are more heterogeneous. Weighted root quantiles in the table are calculated with the same positive weights as the mean curves. No uncertainty on the geometric or yield inputs has been propagated as a probability distribution, so these ranges cannot be interpreted as confidence intervals on a physical crossover temperature.

\begin{figure}[!htbp]\centering\includegraphics[width=.94\linewidth,height=.53\textheight,keepaspectratio]{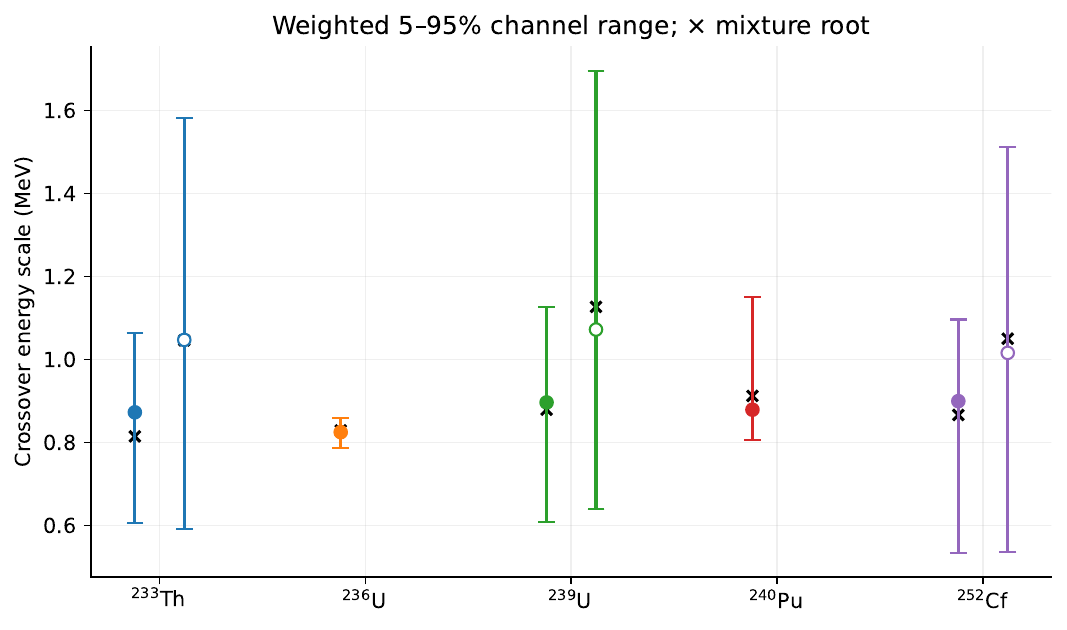}\caption{Weighted channel-root distributions, represented by median and 5--95 percent quantiles. Crosses denote roots of the mean correlation; open points denote the inner geometry. Plotting code was prepared with assistance from ChatGPT (OpenAI); curves and markers are based on the stated numerical inputs.}\end{figure}
\begin{figure}[!htbp]\centering\includegraphics[width=.94\linewidth,height=.53\textheight,keepaspectratio]{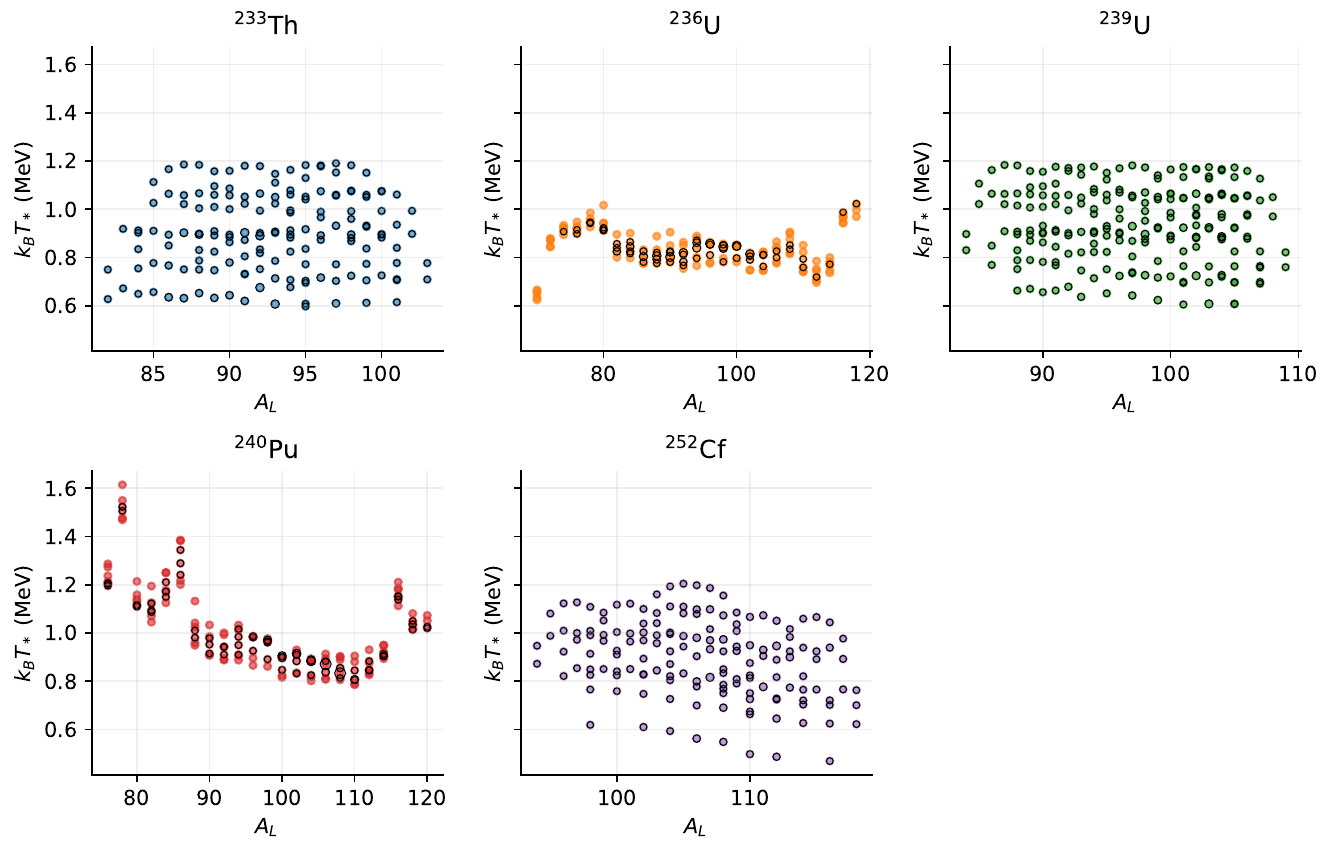}\caption{Root as a function of the primary light-fragment mass for all baseline matrix solutions; black open circles identify positive-weight channels (size increases with weight). Plotting code was prepared with assistance from ChatGPT (OpenAI); curves and markers are based on the stated numerical inputs.}\end{figure}
The system dependence cannot be reduced to the mass asymmetry alone. Shell-dependent equilibrium deformation enters both curvatures and inertias, and the light mass is not a unique identifier of charge or neutron partition. The scatter at a fixed mass in the figure is therefore expected. Since the sample lacks a fully measured joint yield, fine mass or charge structures should not be read as experimental predictions of a universal mass law. A more discriminating experimental design would compare matched isotopic gates, use measured joint yields, and independently constrain the neutron partition and TKE.

\subsection{Primary spins, magnitude correlations and angles}
\begin{table}[!htbp]\centering\small
\caption{Mean primary spin magnitudes at zero occupation and the canonical mixture root, in $\hbar$.}
\begin{tabular}{lrrrrr}\toprule
System & G & $J_L(0)$ & $J_H(0)$ & $J_L(\tau_*)$ & $J_H(\tau_*)$ \\ \midrule
$^{233}\mathrm{Th}$ & B & 6.238 & 7.410 & 7.016 & 9.041 \\
$^{236}\mathrm{U}$ & B & 6.264 & 7.393 & 7.118 & 9.146 \\
$^{239}\mathrm{U}$ & B & 6.844 & 7.549 & 7.843 & 9.410 \\
$^{240}\mathrm{Pu}$ & B & 7.118 & 7.455 & 8.219 & 9.325 \\
$^{252}\mathrm{Cf}$ & B & 7.123 & 7.780 & 8.284 & 9.670 \\
$^{233}\mathrm{Th}$ & I & 7.066 & 8.471 & 7.964 & 10.304 \\
$^{239}\mathrm{U}$ & I & 7.596 & 8.642 & 8.798 & 10.850 \\
$^{252}\mathrm{Cf}$ & I & 7.732 & 8.565 & 9.134 & 10.842 \\
\bottomrule\end{tabular}\end{table}
\begin{figure}[!htbp]\centering\includegraphics[width=.94\linewidth,height=.53\textheight,keepaspectratio]{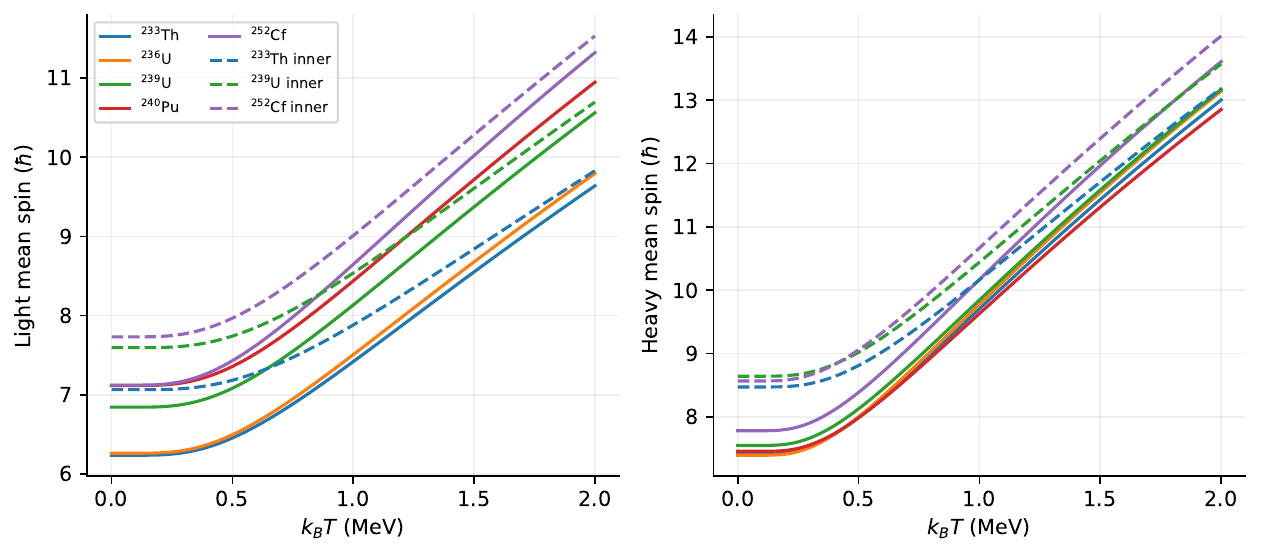}\caption{Primary mean spin magnitudes along the canonical path. Left: light; right: heavy. The heavier partner is not always the higher-spin partner in microscopic reference calculations. Plotting code was prepared with assistance from ChatGPT (OpenAI); curves and markers are based on the stated numerical inputs.}\end{figure}
Because $f_a(\tau)$ increases monotonically for each mode and $u_au_a^T$ is positive semidefinite, $S(\tau)-S_0$ is positive semidefinite. In particular, the increase of every primary mean spin magnitude is an exact consequence of this fixed-geometry canonical model. It is not an adjustable effect. If a data set favors smaller primary magnitudes than the ground-state calculation, heating cannot improve that discrepancy at fixed matrices. A change of inertias, stiffness, geometry, projection, or cascade model would be required. The simultaneous increase of spin and reversal of orientation provides a stronger constraint than either feature separately.

\begin{table}[!htbp]\centering\small
\caption{Correlation diagnostics at the common root. $\bar c$ is the mean within-channel magnitude correlation; $c_{\rm mix}$ includes the between-channel contribution.}
\begin{tabular}{lrrrrrr}\toprule
System & G & $\bar\rho(0)$ & $\rho_\infty$ & $\rho_{\rm rms,*}$ & $\bar c_*$ & $c_{\rm mix,*}$ \\ \midrule
$^{233}\mathrm{Th}$ & B & 0.139 & -0.103 & 0.0266 & 0.00065 & -0.00615 \\
$^{236}\mathrm{U}$ & B & 0.153 & -0.101 & 0.0047 & 0.00002 & -0.01708 \\
$^{239}\mathrm{U}$ & B & 0.160 & -0.101 & 0.0253 & 0.00058 & -0.00503 \\
$^{240}\mathrm{Pu}$ & B & 0.167 & -0.101 & 0.0169 & 0.00026 & -0.01695 \\
$^{252}\mathrm{Cf}$ & B & 0.167 & -0.101 & 0.0265 & 0.00064 & -0.00134 \\
$^{233}\mathrm{Th}$ & I & 0.139 & -0.109 & 0.0396 & 0.00144 & 0.00302 \\
$^{239}\mathrm{U}$ & I & 0.167 & -0.105 & 0.0400 & 0.00146 & 0.00497 \\
$^{252}\mathrm{Cf}$ & I & 0.180 & -0.102 & 0.0397 & 0.00144 & 0.00586 \\
\bottomrule\end{tabular}\end{table}
\begin{figure}[!htbp]\centering\includegraphics[width=.94\linewidth,height=.53\textheight,keepaspectratio]{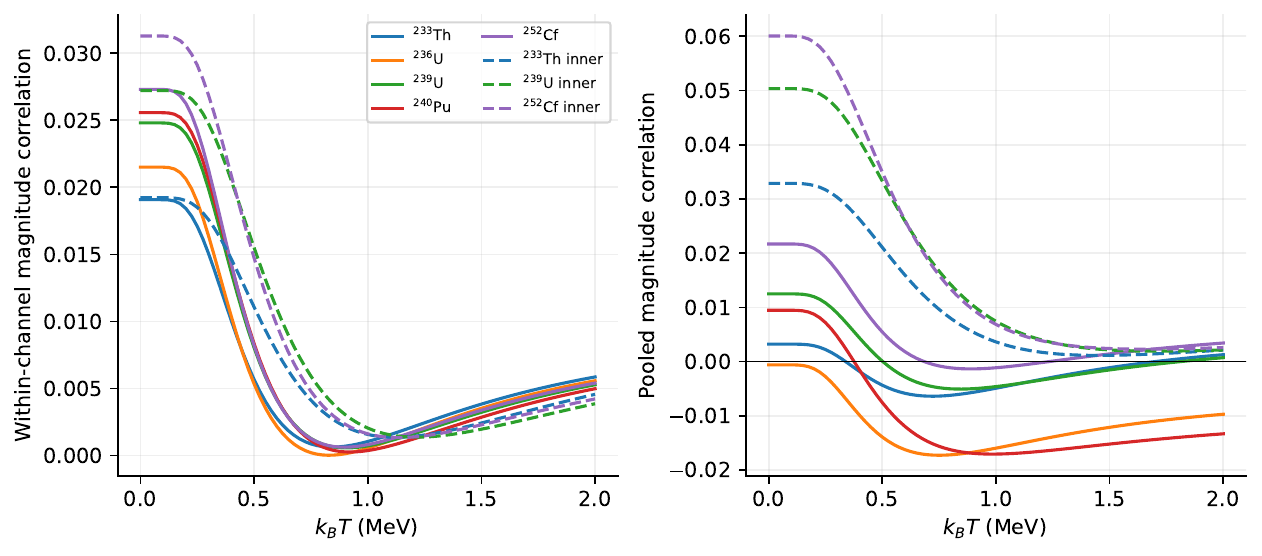}\caption{Mean within-channel magnitude correlation and correlation of the pooled magnitudes. Small magnitudes of these coefficients cannot determine the sign of component correlation. Plotting code was prepared with assistance from ChatGPT (OpenAI); curves and markers are based on the stated numerical inputs.}\end{figure}
\begin{figure}[!htbp]\centering\includegraphics[width=.94\linewidth,height=.53\textheight,keepaspectratio]{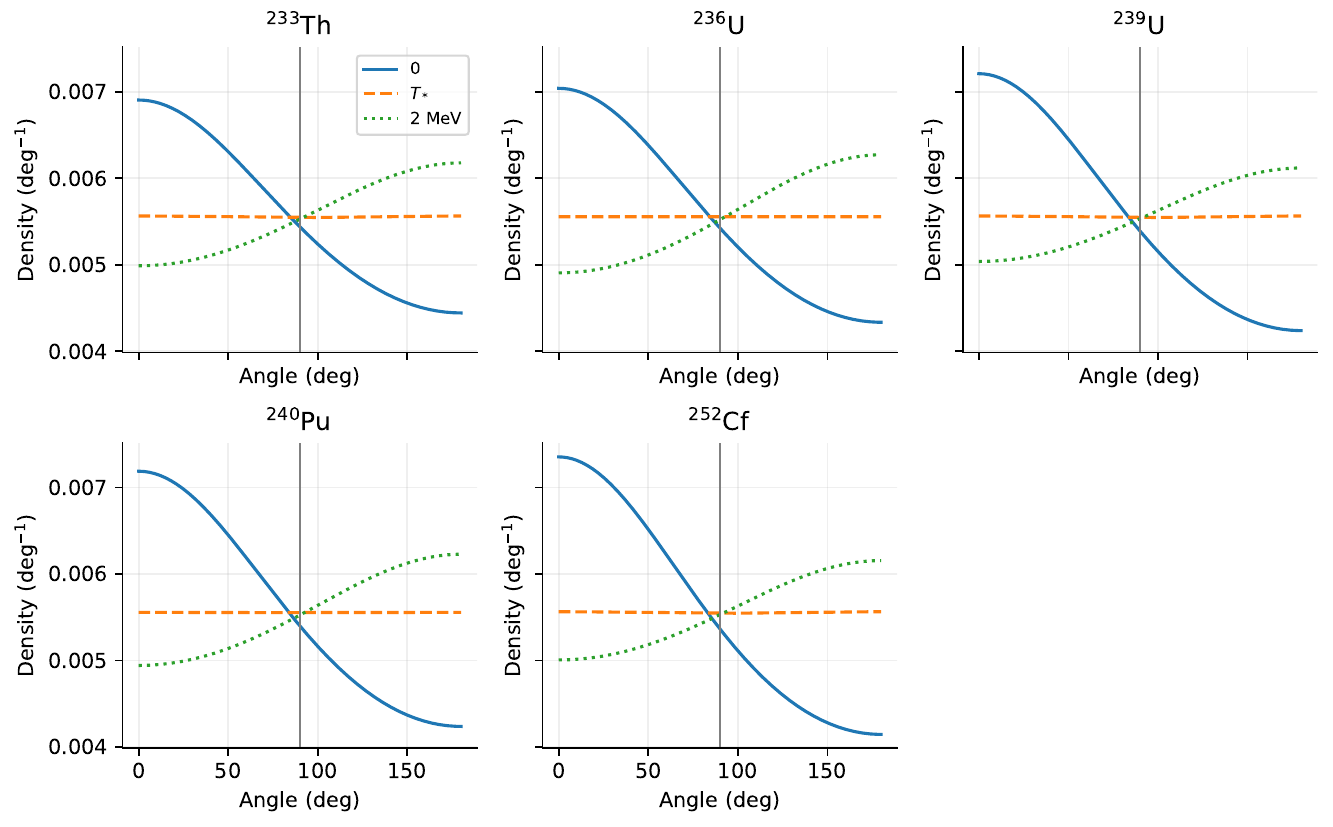}\caption{Opening-angle densities for the five systems at $\tau=0$, the common root, and $\tau=2$ MeV. Inner geometries are used for Th-233, U-239 and Cf-252. The mixture at its root is not necessarily uniform. Plotting code was prepared with assistance from ChatGPT (OpenAI); curves and markers are based on the stated numerical inputs.}\end{figure}
The angle fraction at zero occupation is about 41--43 percent obtuse for the selected geometries. At the common root it is 50 percent by Eq.~\eqref{obt}; in the classical transverse limit it exceeds 55 percent approximately. The within-channel magnitude coefficients near the root are of order $10^{-5}$--$10^{-3}$, whereas pooled magnitude coefficients can be negative because of the between-channel term. The cold limit itself gives weak magnitude correlations. Thus an experimental finding of near-zero magnitude correlation cannot establish whether the cold or the statistical limit is realized. A measurement sensitive to signed orientation or more than one moment is needed.

\subsection{Selective excitation and sensitivity}
\begin{figure}[!htbp]\centering\includegraphics[width=.94\linewidth,height=.53\textheight,keepaspectratio]{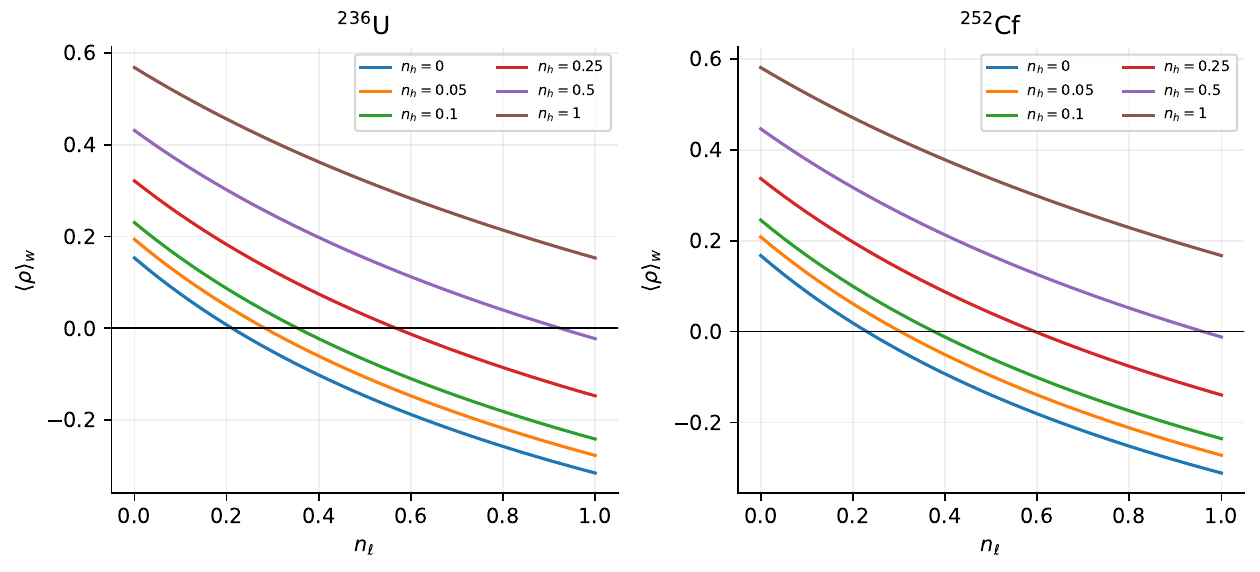}\caption{Nonthermal second-moment correlation for U-236 and Cf-252 baseline ensembles, varying the mean low-mode occupation at fixed high-mode occupation. No Gaussian angle probabilities are assigned to these states. Plotting code was prepared with assistance from ChatGPT (OpenAI); curves and markers are based on the stated numerical inputs.}\end{figure}
\begin{figure}[!htbp]\centering\includegraphics[width=.94\linewidth,height=.53\textheight,keepaspectratio]{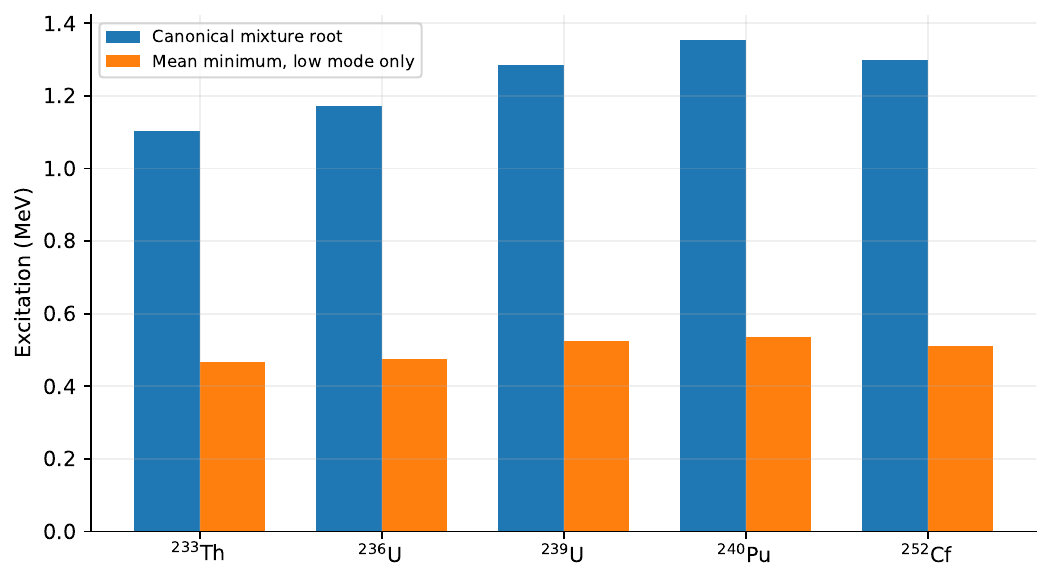}\caption{Canonical excitation energy at the common root versus mean of minimum selective-excitation energies of individual channels. These refer to different optimization problems, not to an identical population for every channel. Plotting code was prepared with assistance from ChatGPT (OpenAI); curves and markers are based on the stated numerical inputs.}\end{figure}
The minimum selective-excitation energy is significantly below the canonical energy at reversal. This is expected: the high mode gives a positive off-diagonal contribution, and its excitation must be compensated by additional low-mode occupation. On a nonthermal trajectory there is no guarantee of crossing; exciting the high mode alone strengthens the positive covariance. Therefore a loss of equilibrium, such as in the transport scenario of Ref.~\cite{r26}, need not follow the canonical curve. The occupation-plane criterion can nevertheless be applied to computed modal second moments provided intermode coherences are negligible. A dynamical calculation would need to track the occupation, coherence and changing eigenvectors along the trajectory. The present analysis neither models that dynamics nor assumes it occurs adiabatically.

\begin{figure}[!htbp]\centering\includegraphics[width=.94\linewidth,height=.53\textheight,keepaspectratio]{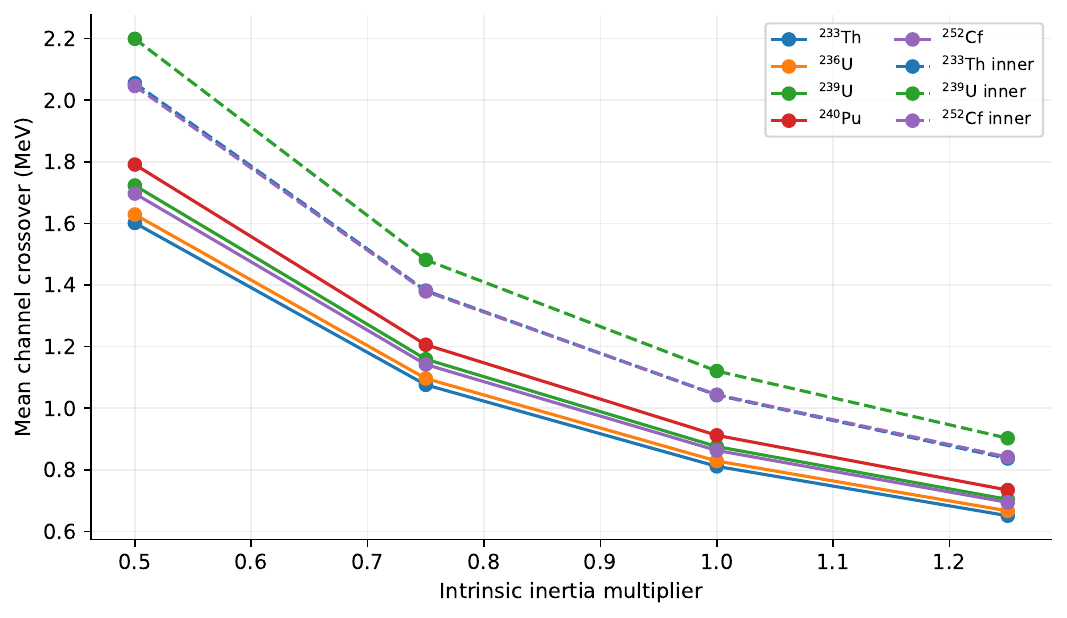}\caption{Sensitivity of the weighted mean of individual channel roots to rescaling the two intrinsic inertias at fixed orbital inertia and potential matrix. This is a controlled parameter variation, not a microscopic pairing calculation. Plotting code was prepared with assistance from ChatGPT (OpenAI); curves and markers are based on the stated numerical inputs.}\end{figure}
\begin{table}[!htbp]\centering\small
\caption{Matched-channel comparison of geometries at identical weights. The entries are means of individual roots, not roots of the system average.}
\begin{tabular}{lrrrrr}\toprule
System & $N$ & $\langle\tau_*\rangle_B$ & $\langle\tau_*\rangle_I$ & $\bar\rho_B(0)$ & $\bar\rho_I(0)$ \\ \midrule
$^{233}\mathrm{Th}$ & 145 & 0.815 & 1.043 & 0.1401 & 0.1393 \\
$^{239}\mathrm{U}$ & 189 & 0.907 & 1.121 & 0.1669 & 0.1674 \\
$^{252}\mathrm{Cf}$ & 118 & 0.914 & 1.044 & 0.1799 & 0.1804 \\
\bottomrule\end{tabular}\end{table}
The matched comparison controls selection: inner-branch geometry raises the root substantially while the cold correlation barely changes. The temperature scale is thus more sensitive to the overall stiffness/inertia scale than the zero-temperature orientation. To test intrinsic inertia dependence independently, the two intrinsic rigid-body inertias were multiplied by factors 0.5, 0.75, 1 and 1.25, keeping $I_0$ and $K$ fixed. The sign reversal survives in every tested solution, but the average root shifts considerably. This variation is not a claim that the actual superfluid inertia is one half the rigid-body value. It is a sensitivity test motivated by the inadequacy of a universal rigid inertia for all fragments and excitation energies. For a common rescaling of all inertias and stiffnesses, the analytic scaling law gives the exact answer; independent rescaling changes the mixing as well.

\section{Microscopic and experimental constraints}
\subsection{Orbital and opening-angle distributions}
\begin{figure}[!htbp]\centering\includegraphics[width=.94\linewidth,height=.53\textheight,keepaspectratio]{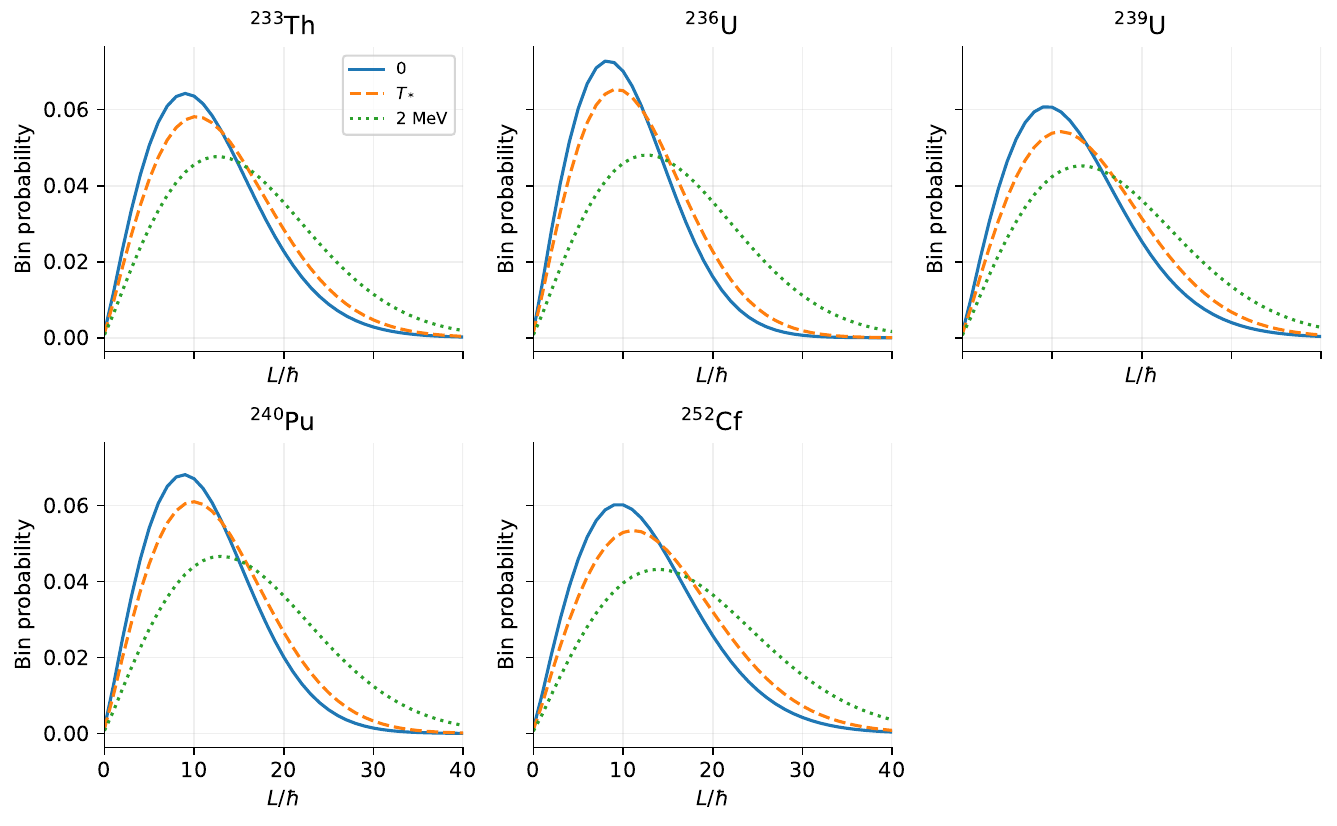}\caption{Binned orbital distributions for five fissioning nuclei at zero occupation, the crossover and 2 MeV. The five curves use the same geometric choice as the angle comparison. Plotting code was prepared with assistance from ChatGPT (OpenAI); curves and markers are based on the stated numerical inputs.}\end{figure}
The orbital distribution responds to both the scale of the covariance and the compensation of transverse spin components. With fixed weights $\langle L^2\rangle$ increases with canonical temperature, since $S(\tau)-S_0$ is positive semidefinite. We compare to the digitized markers of Fig.~1 of Bulgac et al.~\cite{bul} (41 points in $\Lambda=0,\ldots,40$ for each reference functional). We use the total variation distance $d_{\rm TV}=\frac12\sum|p-q|$ after normalization on that interval. Omitted probability is recorded in the accompanying table, rather than silently interpreted as zero. The markers represent theoretical distributions, not experimental measurements. The arithmetic mean extracted from a marker curve is distinct from the root-mean-square value; no reinterpretation of the authors' legend is needed.

\begin{figure}[!htbp]\centering\includegraphics[width=.94\linewidth,height=.53\textheight,keepaspectratio]{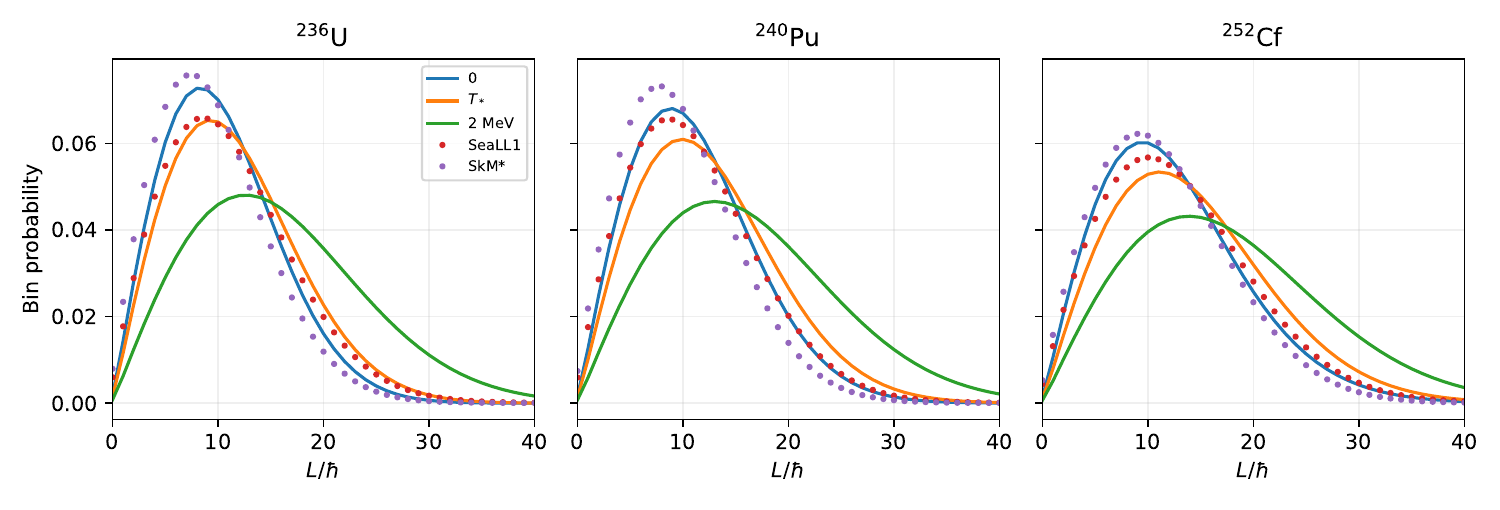}\caption{Orbital benchmarks from Bulgac et al.~\cite{bul}: binned model distributions and digitized SkM* and SeaLL1 markers. Temperature regimes are not chosen by optimizing the plotted curves. Plotting code was prepared with assistance from ChatGPT (OpenAI); curves and markers are based on the stated numerical inputs.}\end{figure}
\begin{table}[!htbp]\centering\small
\caption{Orbital distances to the microscopic markers on $0\leq\Lambda\leq40$, in percent. Both functionals are shown.}
\begin{tabular}{lrrrrrr}\toprule
System & G & Functional & $0$ & $0.5$ & $\tau_*$ & $2$ \\ \midrule
$^{236}\mathrm{U}$ & B & SeaLL1 & 5.36 & 3.83 & 4.16 & 24.96 \\
$^{236}\mathrm{U}$ & B & SkM* & 6.74 & 8.58 & 14.20 & 34.66 \\
$^{240}\mathrm{Pu}$ & B & SeaLL1 & 2.35 & 2.62 & 8.37 & 26.65 \\
$^{240}\mathrm{Pu}$ & B & SkM* & 8.66 & 10.03 & 16.37 & 34.09 \\
$^{252}\mathrm{Cf}$ & B & SeaLL1 & 9.32 & 7.71 & 2.39 & 19.06 \\
$^{252}\mathrm{Cf}$ & B & SkM* & 3.15 & 2.00 & 5.95 & 25.61 \\
$^{252}\mathrm{Cf}$ & I & SeaLL1 & 3.23 & 2.19 & 6.51 & 20.94 \\
$^{252}\mathrm{Cf}$ & I & SkM* & 4.14 & 5.40 & 13.22 & 27.46 \\
\bottomrule\end{tabular}\end{table}
The results do not define a universal optimum angular temperature. In U-236 the orbital distance to SeaLL1 is smaller at the root than at zero occupation, whereas for Pu-240 it grows. For Cf-252 the answer depends on the geometry: the baseline curve improves toward the root, but the inner-branch curve is closer to SeaLL1 at zero or low occupation than at the root. This is a useful negative result. Agreement with a marginal orbital distribution cannot justify a thermal temperature and does not establish the underlying angular population. Nor is the choice between SkM* and SeaLL1 a statistically tested preference; the digitized curves have no supplied covariance matrix, and binning affects their relative distances.

\begin{figure}[!htbp]\centering\includegraphics[width=.94\linewidth,height=.53\textheight,keepaspectratio]{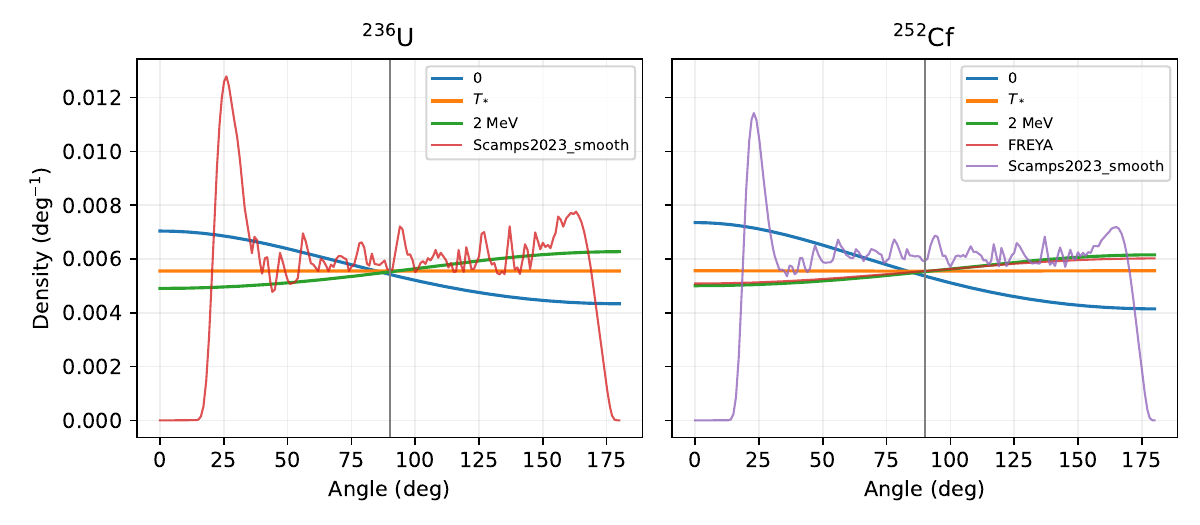}\caption{Comparison to the continuous angular curves extracted from Fig.~3 of Scamps et al.~\cite{sc}. The separate point at 180 degrees is excluded because its probability mass is not supplied. FREYA is the curve displayed in that reference. Plotting code was prepared with assistance from ChatGPT (OpenAI); curves and markers are based on the stated numerical inputs.}\end{figure}
\begin{table}[!htbp]\centering\small
\caption{Distances to normalized continuous reference angle densities, in percent. These do not include the separate 180-degree contribution.}
\begin{tabular}{lrrrrr}\toprule
System & G & Reference & $0$ & $\tau_*$ & $2$ \\ \midrule
$^{236}\mathrm{U}$ & B & Scamps 2023 & 18.07 & 14.76 & 14.53 \\
$^{252}\mathrm{Cf}$ & B & FREYA & 11.09 & 2.67 & 1.15 \\
$^{252}\mathrm{Cf}$ & B & Scamps 2023 & 16.75 & 12.91 & 12.66 \\
$^{252}\mathrm{Cf}$ & I & FREYA & 11.74 & 2.67 & 0.63 \\
$^{252}\mathrm{Cf}$ & I & Scamps 2023 & 17.17 & 12.92 & 12.61 \\
\bottomrule\end{tabular}\end{table}
The revised projection \cite{sc} gives about 53 percent obtuse angles in U-236 and Cf-252, substantially less than the earlier estimate of about 70 percent in Ref.~\cite{bul}. The reference angle is defined by quantum eigenvalues, $\cos\phi=[\Lambda(\Lambda+1)-J_L(J_L+1)-J_H(J_H+1)]/[2\sqrt{J_L(J_L+1)J_H(J_H+1)}]$, for nonzero $J_L,J_H$. This is not identical to the classical vector angle in our planar model. Warming the transverse modes moves the obtuse probability in the correct direction, and reduces the distance to the smooth microscopic curve, but it does not eliminate the discrepancy in shape. The agreement with FREYA improves much more substantially. This is expected because the classical limit of the present covariance is of the transverse equilibrium type. The quantum longitudinal components and the longitudinal projection distributions in Refs.~\cite{sc,li} are not generated by warming two transverse modes. The strict axial sector must be tested separately against these observables.

\subsection{Primary spin marginals from AMPLIFI}
For U-236 and Pu-240 the previous atlas provides a matched primary-fragment microscopic distribution \cite{mare}. The comparison uses the arithmetic mean of each available tabulated marginal, not the effective spin extracted from its second moment. Only the positive-weight support contributes to weighted statistics. For each partner the weighted RMS is $[\sum_iw_i(\bar J_i^{\rm model}-\bar J_i^{\rm ref})^2]^{1/2}$ over matched channels. Neither the atlas nor the reference orbital curve is used to infer the finite-$\tau$ covariance. Their relationship to the inherited geometry and neutron inputs is not assumed to be entirely independent of earlier calibration.

\begin{table}[!htbp]\centering\small
\caption{Matched arithmetic mean spins and weighted RMS deviations in $\hbar$. L and H denote light and heavy partners.}
\begin{tabular}{lrrrrrr}\toprule
System & Side & Ref. & $J(0)$ & $J(\tau_*)$ & RMS(0) & RMS($\tau_*$) \\ \midrule
$^{236}\mathrm{U}$ & H & 6.067 & 7.393 & 9.146 & 2.327 & 3.614 \\
$^{236}\mathrm{U}$ & L & 6.133 & 6.264 & 7.118 & 0.943 & 1.345 \\
$^{240}\mathrm{Pu}$ & H & 4.840 & 7.455 & 9.325 & 3.209 & 4.891 \\
$^{240}\mathrm{Pu}$ & L & 7.488 & 7.118 & 8.219 & 0.869 & 1.062 \\
\bottomrule\end{tabular}\end{table}
\begin{figure}[!htbp]\centering\includegraphics[width=.94\linewidth,height=.53\textheight,keepaspectratio]{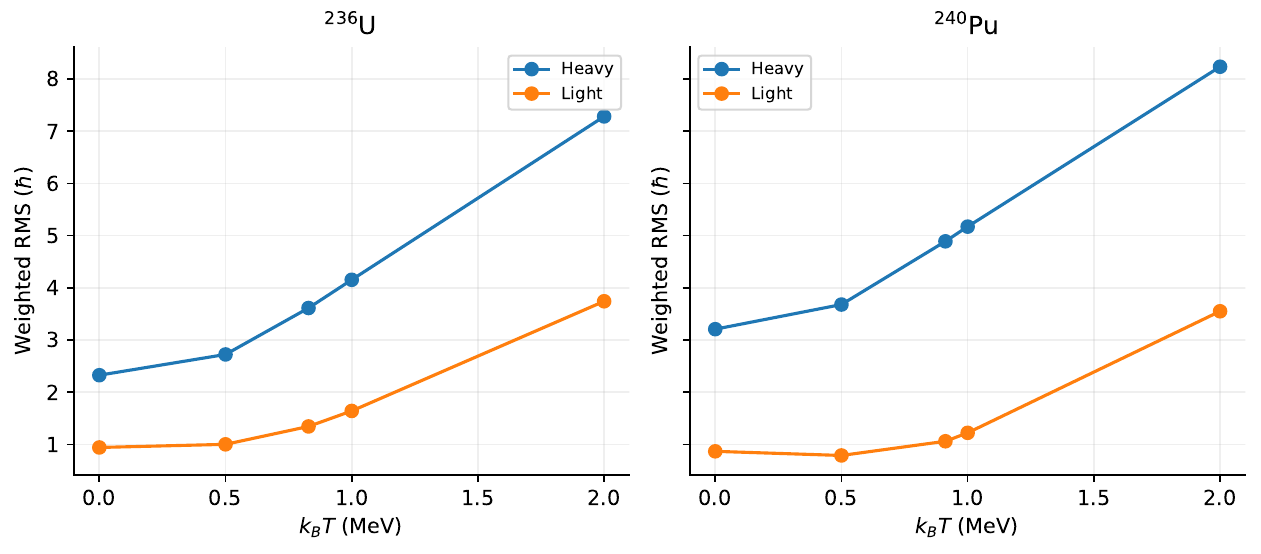}\caption{Weighted deviations from AMPLIFI arithmetic means for each partner. Heating at fixed matrices increases the heavy-fragment discrepancy. Plotting code was prepared with assistance from ChatGPT (OpenAI); curves and markers are based on the stated numerical inputs.}\end{figure}
The cold calculation already overestimates the heavy-fragment mean, especially for Pu-240. Heating makes this discrepancy larger. Therefore the temperature at which the angular correlation changes sign is not a simultaneous optimum of the spin marginals. This inconsistency is more informative than a fit of any single curve. A refined calculation would need shell- and pairing-dependent inertias and a consistent projection of quantum spin distributions. The present analysis cannot determine whether these changes would preserve the entire numerical crossover interval. The exact sign criterion remains applicable to any revised positive matrices satisfying its conditions.

\subsection{Post-neutron spin comparison}
Wilson et al.~\cite{wil} infer post-neutron spins with an average correction for unobserved statistical gamma transitions. To provide a diagnostic rather than a full evaporation model, we use $\bar J_{\rm res}^{\rm proxy}=\max(0,\bar J_{\rm prim}-\alpha n)$ with $\alpha=0$, 0.536, 1.10 and 1.23 $\hbar$/neutron. These values are scenarios from earlier analyses, not universal measured neutron-spin losses. In particular, the stochastic variation of spin in the Wilson model is not a signed deterministic decrement; conditional spin-loss estimates of Gjestvang et al.~\cite{gj} concern selected residual pairs and entry spins. It is not justified to transfer them as a universal constant. The proxy also does not enforce discrete spin and parity selection or propagate angular correlation through the neutron and photon cascade. We average the proxy within each residual isotope with the same model weights and compute an unweighted isotope RMS, not a statistical likelihood.

\begin{table}[!htbp]\centering\small
\caption{Inner-geometry isotope RMS and signed bias at fixed $\alpha=1.23$, in $\hbar$.}
\begin{tabular}{lrrrrr}\toprule
System & $N$ & RMS(0) & RMS($\tau_*$) & Bias(0) & Bias($\tau_*$) \\ \midrule
$^{233}\mathrm{Th}$ & 29 & 1.321 & 2.425 & 0.717 & 2.093 \\
$^{239}\mathrm{U}$ & 32 & 1.080 & 2.162 & 0.098 & 1.760 \\
$^{252}\mathrm{Cf}$ & 27 & 1.345 & 1.356 & -0.829 & 0.929 \\
\bottomrule\end{tabular}\end{table}
\begin{figure}[!htbp]\centering\includegraphics[width=.94\linewidth,height=.53\textheight,keepaspectratio]{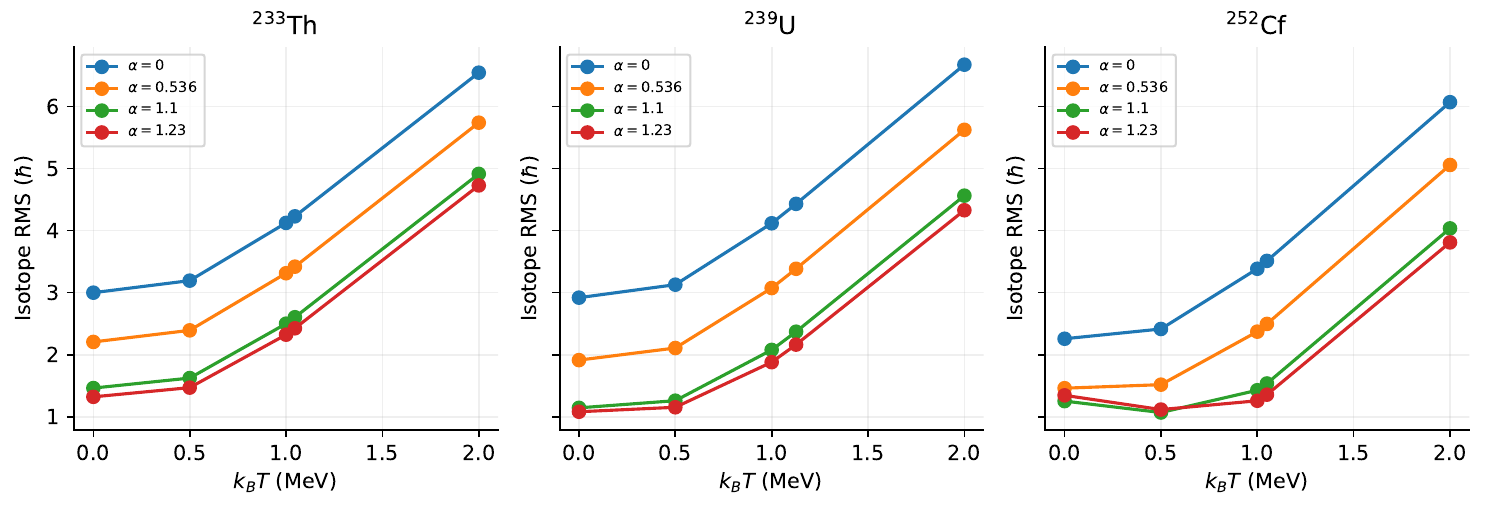}\caption{Isotope RMS deviations from Wilson post-neutron values for four deterministic decrement scenarios. The temperature grid includes the common crossover. Plotting code was prepared with assistance from ChatGPT (OpenAI); curves and markers are based on the stated numerical inputs.}\end{figure}
At the crossover the spin proxy becomes less accurate for Th-233 and U-239 at fixed $\alpha=1.23$; Cf-252 is less sensitive in this particular comparison. No uncertainty on $\alpha$ or the joint yield was inferred from these residuals. The data used to construct the candidate support are also used in evaluating the comparison, so the procedure is not a held-out experimental validation. In order to use the residual spins as a genuine independent constraint on angular occupation, the evaporation response needs to be determined from independently measured multiplicities and spectra, or from a separately validated event-by-event cascade.

\subsection{The $^{144}$Ba TKE measurement}
Giha et al.~\cite{giha} measured the $^{144}$Ba spin at entry to the observed cascade in spontaneous Cf-252 fission using Gammasphere with a twin Frisch-gridded ionization chamber. They report a weak variation (about half a unit of angular momentum over TKE 158--203 MeV) and an inclusive mean 6.96$\pm$0.21 $\hbar$. The TKE resolution is of order 3--4 MeV FWHM; fragment mass resolution is of order 5--6 mass units. Their comparison to Wilson quotes a value 7.11$\pm$0.09 $\hbar$ on the corresponding entry-spin convention. Wilson's extended data table instead reports 8.11$\pm$0.09 $\hbar$ including the correction for unobserved statistical gamma transitions. The difference of one unit is important; these are not two independent measurements of an identical quantity. The seven numerical TKE-bin values and their covariance were not recovered for the present work. We use only the published range, trend and inclusive value, and do not invent experimental points or fit a slope.

To illustrate identifiability, we select the 13 inner-geometry channels feeding the residue $^{144}$Ba (16 in the baseline). Each channel has one deterministic proxy $\mathrm{TKE}_i=Q_i-U_L-U_H$, not a physical event-by-event TKE distribution. We smear this proxy by a Gaussian of FWHM 3.5 MeV and use three illustrative bins, 158--175, 175--190 and 190--203.5 MeV. These are our model bins, not the seven experimental bins. For a channel at $x_i$, its bin weight is $w_i[\Phi((b-x_i)/\sigma)-\Phi((a-x_i)/\sigma)]$. This weights a deterministic channel mixture; it does not simulate the response of the full chamber, acceptance, mass reconstruction, Doppler correction or gamma coincidence selection. We report the primary mean and two neutron-decrement proxies at zero and 1 MeV angular occupation.

\begin{table}[!htbp]\centering\small
\caption{Illustrative TKE proxy bins for channels feeding $^{144}$Ba. Model spin magnitudes in $\hbar$; these are not experimental bin values.}
\begin{tabular}{lrrrrr}\toprule
$\tau$ & TKE (MeV) & $\langle n_H\rangle$ & $J_{\rm prim}$ & $J_{0.536}$ & $J_{1.23}$ \\ \midrule
0.0 & 158--175 & 2.999 & 10.412 & 8.805 & 6.723 \\
0.0 & 175--190 & 2.000 & 8.730 & 7.658 & 6.270 \\
0.0 & 190--203.5 & 0.000 & 6.133 & 6.133 & 6.133 \\
1.0 & 158--175 & 2.999 & 11.943 & 10.335 & 8.254 \\
1.0 & 175--190 & 2.000 & 10.776 & 9.704 & 8.316 \\
1.0 & 190--203.5 & 0.000 & 9.070 & 9.070 & 9.070 \\
\bottomrule\end{tabular}\end{table}
\begin{figure}[!htbp]\centering\includegraphics[width=.94\linewidth,height=.53\textheight,keepaspectratio]{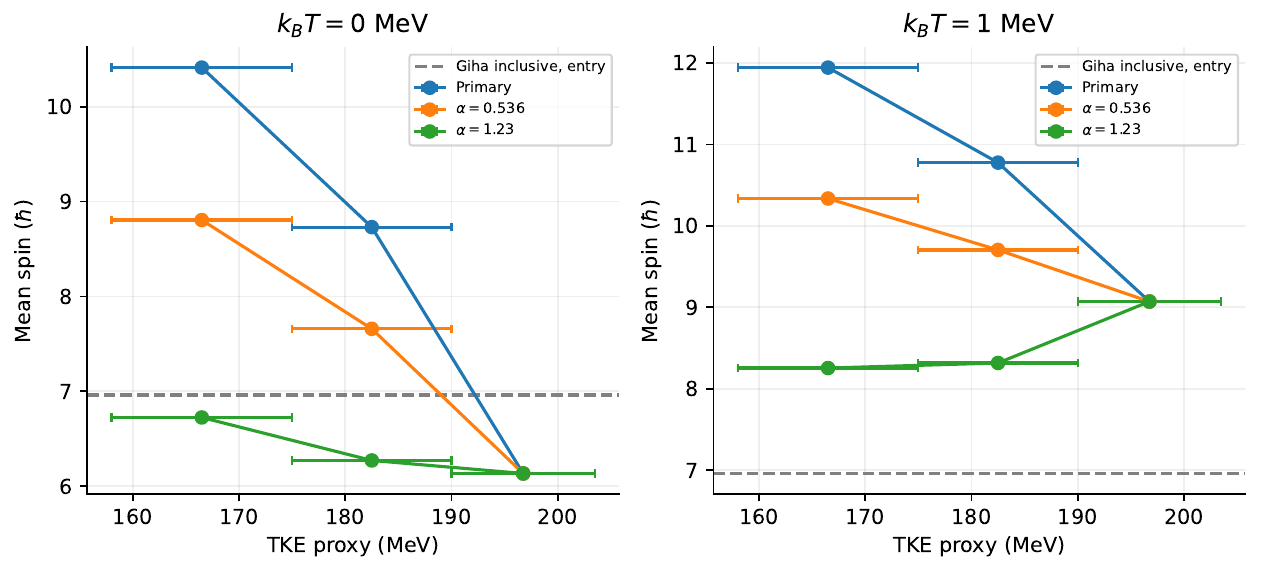}\caption{Model diagnostic of TKE dependence for channels feeding the residue $^{144}$Ba, at zero and 1 MeV occupation scale. Horizontal error bars are bin half-widths, not uncertainties. Dashed horizontal line: reported inclusive Giha entry-spin value, not a post-neutron model target. Plotting code was prepared with assistance from ChatGPT (OpenAI); curves and markers are based on the stated numerical inputs.}\end{figure}
The cold primary mean decreases from 10.412 to 6.133 $\hbar$ between the lowest and highest model bins. The $\alpha=1.23$ neutron proxy decreases only from 6.723 to 6.133, a difference of 0.590 $\hbar$. At 1 MeV the same proxy instead increases from 8.254 to 9.070. The effect arises from the correlation of the neutron partition with the deterministic TKE proxy: the low bin receives almost three neutrons on average from the heavy fragment, whereas the high bin essentially receives none. A weak residual-spin trend may thus reflect cancellation between the primary-spin trend and evaporation, even if the primary spins are strongly TKE-dependent. The numerical resemblance of 0.590 to the published variation is not an experimental fit or validation. The gamma-stage mismatch alone prevents such an interpretation. The physical observation motivates joint constraints on TKE, isotope, neutron multiplicity and spin, not a conclusion that the cold hypothesis has been established.

\section{Experimental discrimination and limitations}
\subsection{From primary covariance to measured gamma rays}
A joint signed orientation measurement would discriminate the two sides of the crossover more directly than the correlation of spin magnitudes. The proposal by Randrup, Døssing and Vogt \cite{rdv} to analyze photons from complementary fragments illustrates a possible route. Unpolarized gamma angular distributions primarily probe alignment tensors, which are even under reversal of the spin direction. They cannot generally distinguish parallel from antiparallel spin vectors without additional polarization information. Photon helicity correlations may carry the missing sign information, but their analyzing power after neutron and statistical gamma emission must be calculated. A measurement of the relative orbital quantum number in coincidence is difficult; the present temperature criterion does not require that it be measured in isolation, but a combination of joint observables is necessary to identify the relevant covariance.

\begin{equation}W_\gamma(\vartheta)=1+a_2P_2(\cos\vartheta)+a_4P_4(\cos\vartheta)+\cdots.\end{equation}
The coefficients are functions of the spin density matrix, multipolarities, mixing ratios and the cascade. Even an ideal transverse classical orientation with $\langle P_2(\cos\vartheta_J)\rangle=-1/2$ does not imply $a_2=-1/2$ for the photons. The 1976 measurements of Wolf and Cheifetz \cite{an76} found strong E2 anisotropy in selected Xe and Ba fragments, interpreted as transverse alignment. They constrain the alignment axis, not the signed mutual orientation. Alignment methods \cite{align}, and the recent Haug conference contribution \cite{haug} provide relevant experimental context. The latter reports the use of a fragment chamber and Gammasphere; its final tabulated angular coefficients and covariance were not obtained. We therefore do not present a fit of those distributions. Isomeric ratios at variable excitation \cite{isomer} and measured neutron multiplicities offer complementary constraints on the population and de-excitation steps.

\subsection{A falsifiable programme}
A prospective experiment should first define matched primary mass, charge, parity and excitation gates and determine the TKE response and neutron partition without the spin correlations used for testing. A quantum projection of the two-mode state must enforce total angular momentum and spin-parity selection. It should then be propagated through a validated spin-dependent neutron and photon cascade, with the detector acceptance folded into predicted coincidence observables. The primary comparison would use the joint likelihood of spin-sensitive photon yields and angular or polarization coefficients rather than only a fitted mean spin. A test of the reversal would require data on both sides of the predicted occupation boundary, with independent constraints on the angular energy scale. A change of sign with no concomitant growth of mean spin at matched geometry would contradict the canonical fixed-matrix path, though it could be consistent with a nonthermal path or changed matrices. A sizeable longitudinal component in a matched even-even primary sample would contradict the strict transverse sector, independent of the crossover.

In the absence of signed orientation data, the present results establish a model prediction and explicit identifiability limitations. They do not establish an observed crossover. At fixed matrices, thermal broadening increases the primary magnitudes and orbital scale; the AMPLIFI comparison, in particular, disfavors interpreting the angular crossover as a simultaneous improvement of all distributions. A single angular temperature must not be estimated by minimizing a marginal distance and then claimed to be measured. A future fit should specify a parameterization of $M,K$ and the occupation law before testing, propagate their uncertainties and correlations, and reserve independent data for validation. Different excitation energies may change the relative abundance of channels as well as their shapes, violating the fixed-weight monotonicity argument for a physical mixture.

\subsection{Relation to the previous cold and statistical mechanisms}
The cold hypothesis and the statistical nucleon-exchange mechanism are physically distinct dynamical pictures. Our interpolation establishes equality of an equilibrium covariance limit, not equality of microscopic processes. At high occupation the potential no longer enters the leading momentum covariance, whereas in the ground state the interaction curvature and the kinematic inertia enter together. The sign criterion makes this competition explicit. The new transport calculations \cite{r25,r26} emphasize that mode populations may remain out of equilibrium, providing motivation for the occupation-space rather than the temperature-only criterion. The dinuclear calculations \cite{sh,rah,rah26} connect angular distributions with the shape and TKE at scission. Our result is complementary: for any such calculation reducible to two positive coupled transverse modes, one can test $1<r_*<q$ and the excitation bound without fitting an angle histogram. Extending to nonaxial or additional modes would require a new criterion; several competing energy ratios could produce more than one crossing or none.

\section{Conclusions}
We have formulated a quantum-to-classical crossover in the transverse angular subsystem of an axially symmetric scission configuration. The central result is the necessary and sufficient inequality $1<r_*<e_h/e_\ell$ under opposite-signed low- and high-mode contributions, which guarantees a unique canonical reversal of component covariance. Its extension to number-diagonal nonthermal populations gives a selective-excitation bound that is smaller than the canonical excitation energy. In the archived 1291 stable matrix solutions, the criterion holds throughout; the baseline system-level roots are 0.814--0.912 MeV, and the alternative inner-branch roots 1.046--1.127 MeV. The channel spread and intrinsic-inertia sensitivity prohibit an unqualified universal nuclear temperature interpretation.

The same canonical path necessarily increases primary spin magnitudes and the orbital second moment, so angular agreement cannot be optimized independently of those observables. Weak magnitude correlations persist in both limits and are particularly small near the crossover. The comparisons with AMPLIFI and microscopic orbital and angle distributions show partial agreement and clear tensions. The illustrative Ba-144 TKE analysis shows how evaporation can mask a primary-spin trend; it is not a reproduction of the seven experimental bins. The missing joint yields, spin-dependent cascade, exact angular-momentum projection, longitudinal dynamics and self-consistent energy balance delimit the present model. These limitations point to specific independent measurements and falsification criteria. The result should be interpreted as a prediction of the dependence of transverse covariance on angular-mode occupation, not as proof of cold fission or a measured phase transition.

\appendix\section{Numerical verification and reproducibility}
The generalized eigenproblem was solved by symmetric positive-definite eigensolvers in Python. The archived covariance was recovered to $7.11\times10^{-14}$ in the numerical units of $\hbar^2$; the maximum residual of $4S_0M^{-1}S_0-K$ is $1.03\times10^{-12}$ in MeV. The classical asymptote at the purely numerical test scale $\tau=10^5$ MeV agrees with $M$ to $8.33\times10^{-9}$ in the inertia units. The common scaling test for factors 0.5 and 2 gives a maximum root deviation $8.85\times10^{-13}$ MeV. Each root has $|S_{12}(\tau_*)|<10^{-8}$; the angular densities and binned orbital probabilities including their tail were checked for normalization. The very large numerical temperature is solely a limiting test, not a physical prediction. All retained rows have positive matrices. The exact input tables, Python scripts, checks and output distributions accompany the paper. An independent Wolfram Language implementation is supplied but has not been executed in this environment.

\section{Data and interpretation boundaries}
The archived prior calculations of interaction potentials are included for provenance and are not represented as newly performed integrations. The new numerical work re-evaluates all matrix solutions, canonical and population-dependent covariances, roots, energy scales, sensitivity and distributions. The common archived matrices and zero-occupation baseline are also used in companion studies of ground-state correlation signs and orbital-conditioned orientation. The finite-occupation reversal criterion, canonical roots, and nonthermal excitation bound are the additional results examined here; the common baseline is not an independent replication.

\section*{Data availability}
The accompanying computational material contains the numerical inputs and output, executable Python workflow, Wolfram Language implementation and verification records. External data sources are cited; no unpublished event data are included.

\section*{Acknowledgments}
This work was supported by the Russian Science Foundation under Grant No. \href{https://www.rscf.ru/upload/iblock/baf/99vu3fqix0zcid15a6ducl73rrh3gyp3.pdf}{25-22-00697}.
\section*{Declaration of generative AI and AI-assisted technologies in the manuscript preparation process}
\href{https://chatgpt.com/}{ChatGPT} (OpenAI; GPT-6.2 was used for final preparation) was used to assist with mathematical derivations and checks, numerical analysis, Python and Wolfram Language code development, preparation of data-derived plots, literature organization, English translation, and language editing. The authors have reviewed the manuscript and take full responsibility for its content, including the scientific claims and conclusions.

\begin{thebibliography}{99}
\bibitem{nix} J. R. Nix and W. J. Swiatecki, Nucl. Phys. 71 (1965) 1. doi:\href{https://doi.org/10.1016/0029-5582(65)90038-6}{\nolinkurl{10.1016/0029-5582(65)90038-6}}.
\bibitem{nixrep} J. R. Nix and W. J. Swiatecki, Studies in the Liquid-Drop Theory of Nuclear Fission, report (1964), pp. 53, 113. https://escholarship.org/uc/item/58g417h3.
\bibitem{bohr} A. Bohr and B. R. Mottelson, Nuclear Structure, Vol. II, Benjamin, Reading, 1975.
\bibitem{kad} S. G. Kadmensky, D. E. Lyubashevsky, A. A. Pisklyukov and D. A. Stepanov, Uchenye Zapiski Fizicheskogo Fakulteta Moskovskogo Universiteta 1 (2024) 2410102.
\bibitem{own} D. E. Lyubashevsky, A. A. Pisklyukov, S. V. Klyuchnikov and P. V. Kostryukov, Phys. Rev. C 111 (2025) 054601. doi:\href{https://doi.org/10.1103/PhysRevC.111.054601}{\nolinkurl{10.1103/PhysRevC.111.054601}}.
\bibitem{cpc} D. E. Lyubashevsky et al., Chinese Phys. C 50 (2026) 024102. doi:\href{https://doi.org/10.1088/1674-1137/ae07b5}{\nolinkurl{10.1088/1674-1137/ae07b5}}.
\bibitem{wil} J. N. Wilson et al., Nature 590 (2021) 566--570. doi:\href{https://doi.org/10.1038/s41586-021-03304-w}{\nolinkurl{10.1038/s41586-021-03304-w}}.
\bibitem{rv} J. Randrup and R. Vogt, Phys. Rev. Lett. 127 (2021) 062502. doi:\href{https://doi.org/10.1103/PhysRevLett.127.062502}{\nolinkurl{10.1103/PhysRevLett.127.062502}}.
\bibitem{r22} J. Randrup, Phys. Rev. C 106 (2022) L051601. doi:\href{https://doi.org/10.1103/PhysRevC.106.L051601}{\nolinkurl{10.1103/PhysRevC.106.L051601}}.
\bibitem{bul} A. Bulgac, I. Abdurrahman, K. Godbey and I. Stetcu, Phys. Rev. Lett. 128 (2022) 022501. doi:\href{https://doi.org/10.1103/PhysRevLett.128.022501}{\nolinkurl{10.1103/PhysRevLett.128.022501}}.
\bibitem{sc} G. Scamps, I. Abdurrahman, M. Kafker, A. Bulgac and I. Stetcu, Phys. Rev. C 108 (2023) L061602. doi:\href{https://doi.org/10.1103/PhysRevC.108.L061602}{\nolinkurl{10.1103/PhysRevC.108.L061602}}.
\bibitem{li} B. Li et al., Intrinsic Generation of Angular Momenta and Entanglement in Fission, Phys. Rev. Lett. 136 (2026) 252502. doi:\href{https://doi.org/10.1103/tyht-frnf}{\nolinkurl{10.1103/tyht-frnf}}.
\bibitem{st} I. Stetcu et al., Phys. Rev. Lett. 127 (2021) 222502. doi:\href{https://doi.org/10.1103/PhysRevLett.127.222502}{\nolinkurl{10.1103/PhysRevLett.127.222502}}.
\bibitem{wil72} J. B. Wilhelmy et al., Phys. Rev. C 5 (1972) 2041. doi:\href{https://doi.org/10.1103/PhysRevC.5.2041}{\nolinkurl{10.1103/PhysRevC.5.2041}}.
\bibitem{gj} D. Gjestvang et al., Phys. Rev. C 114 (2026) 044609. doi:\href{https://doi.org/10.1103/8ptt-pvc8}{\nolinkurl{10.1103/8ptt-pvc8}}.
\bibitem{giha} N. P. Giha et al., Phys. Rev. C 111 (2025) 014605. doi:10.1103/PhysRevC.111.014605; arXiv:2412.15898.
\bibitem{sh} T. M. Shneidman et al., Quantum-mechanical description of angular motion of fission fragments at scission, Phys. Rev. C 111 (2025) 064621. doi:\href{https://doi.org/10.1103/ltv2-4141}{\nolinkurl{10.1103/ltv2-4141}}.
\bibitem{rah} A. Rahmatinejad et al., Phys. Rev. C 112 (2025) 044610. doi:\href{https://doi.org/10.1103/yklf-mh6w}{\nolinkurl{10.1103/yklf-mh6w}}.
\bibitem{rah26} A. Rahmatinejad et al., Sawtooth Mass Dependence of Fission-Fragment Angular Momenta in the Spontaneous Fission of 252Cf, Chinese Phys. C (2026). doi:\href{https://doi.org/10.1088/1674-1137/aeba7a}{\nolinkurl{10.1088/1674-1137/aeba7a}}.
\bibitem{r26} J. Randrup, P. Nadtochy, C. Schmitt and K. Mazurek, Phys. Rev. C 113 (2026) 044605. doi:\href{https://doi.org/10.1103/pn6j-v6ym}{\nolinkurl{10.1103/pn6j-v6ym}}.
\bibitem{frdm} P. Möller, A. J. Sierk, T. Ichikawa and H. Sagawa, At. Data Nucl. Data Tables 109--110 (2016) 1--204. doi:\href{https://doi.org/10.1016/j.adt.2015.10.002}{\nolinkurl{10.1016/j.adt.2015.10.002}}.
\bibitem{skm} J. Bartel, P. Quentin, M. Brack, C. Guet and H.-B. Håkansson, Nucl. Phys. A 386 (1982) 79--100. doi:\href{https://doi.org/10.1016/0375-9474(82)90403-1}{\nolinkurl{10.1016/0375-9474(82)90403-1}}.
\bibitem{ame} M. Wang et al., The AME 2020 atomic mass evaluation (II), Chinese Phys. C 45 (2021) 030003. doi:\href{https://doi.org/10.1088/1674-1137/abddaf}{\nolinkurl{10.1088/1674-1137/abddaf}}.
\bibitem{endf} M. B. Chadwick et al., Nucl. Data Sheets 112 (2011) 2887--2996. doi:\href{https://doi.org/10.1016/j.nds.2011.11.002}{\nolinkurl{10.1016/j.nds.2011.11.002}}.
\bibitem{mare} P. Marević, N. Schunck and M. Verriere, Phys. Rev. C 113 (2026) 014612; arXiv:2506.10777v2 (data version); doi:\href{https://doi.org/10.1103/yr2c-nvf3}{\nolinkurl{10.1103/yr2c-nvf3}}.
\bibitem{rdv} J. Randrup, T. Døssing and R. Vogt, Phys. Rev. C 106 (2022) 014609. doi:\href{https://doi.org/10.1103/PhysRevC.106.014609}{\nolinkurl{10.1103/PhysRevC.106.014609}}.
\bibitem{an76} A. Wolf and E. Cheifetz, Phys. Rev. C 13 (1976) 1952. doi:\href{https://doi.org/10.1103/PhysRevC.13.1952}{\nolinkurl{10.1103/PhysRevC.13.1952}}.
\bibitem{align} A. Chalil, O. Litaize, T. Materna and A. Chebboubi, Phys. Rev. C 109 (2024) 014605. doi:\href{https://doi.org/10.1103/PhysRevC.109.014605}{\nolinkurl{10.1103/PhysRevC.109.014605}}.
\bibitem{haug} H. Haug et al., Angular distribution measurements of fission fragment gamma rays, Fission 2026, ILL, March 2026 (conference contribution). https://workshops.ill.fr/event/549/contributions/2529/.
\bibitem{isomer} S. Cannarozzo et al., Phys. Rev. C 111 (2025) L031601. doi:\href{https://doi.org/10.1103/PhysRevC.111.L031601}{\nolinkurl{10.1103/PhysRevC.111.L031601}}.
\bibitem{r25} J. Randrup, Acta Phys. Pol. B Proc. Suppl. 18 (2025) 2-A11. doi:\href{https://doi.org/10.5506/APhysPolBSupp.18.2-A11}{\nolinkurl{10.5506/APhysPolBSupp.18.2-A11}}.
\end{thebibliography}
\end{document}